\documentclass[trackchanges,twocolumn]{aastex701}
\usepackage{hyperref}
\begin{document}

\title{On the nature of elusive stellar systems in the Milky-Way halo: DELVE 6 and Reticulum III}

\newcommand{\ufrgs}{Instituto de Física, Universidade Federal do Rio Grande do Sul (UFRGS), Av. Bento Goncalves, 9500 Porto Alegre, RS, Brazil}
\newcommand{\yale}{Department of Astronomy, Yale University, New Haven, CT 06520, USA}

\author[gname=Guilherme,sname='Müller']{G. Müller}
\affiliation{\ufrgs}
\email[show]{muller.lopes@ufrgs.br}  

\author[gname=Basílio, sname='Santiago']{B. X. Santiago} 
\affiliation{\ufrgs}
\email{basilio.santiago@ufrgs.br}

\author[gname=William,sname=Cerny]{W. Cerny}
\affiliation{\yale}
\email{william.cerny@yale.edu}






\begin{abstract}

In this work, we present a homogeneous reanalysis of the faint halo systems Reticulum III and DELVE 6 using deep imaging obtained with the Gemini South Multi-Object Spectrograph (GMOS-S). The photometry reaches significantly fainter magnitudes than the discovery data, allowing improved constraints on their structural and stellar population properties. We used and validated a Markov Chain Monte Carlo analysis method using simulated objects and synthetic color-magnitude diagrams before applying it to the observations. Structural parameters were derived through maximum-likelihood fitting of Plummer density profiles, while stellar population properties were obtained by fitting $\alpha$-enhanced BaSTI isochrones to the photometric data. We also estimated the total luminosities and stellar masses of both systems through synthetic population modeling. Our analysis is consistent with previous studies indicating that Reticulum III is an ultra-faint dwarf galaxy hosting an old, metal-poor stellar population. DELVE 6, is consistent with an ultra-faint halo compact stellar system, although its classification as an ultra-faint dwarf galaxy cannot yet be ruled out. The deeper GMOS-S observations provide substantially improved constraints on the structural parameters, luminosities, and stellar populations of both systems compared to earlier studies, highlighting the importance of deep photometric imaging for accurately characterizing the growing population of faint Milky Way halo systems.

\end{abstract}

\keywords{\uat{Dwarf galaxies}{416} --- \uat{Star clusters}{1567}}


\section{Introduction} 

In the last decades, the number of known stellar systems in the Milky Way halo has dramatically increased with the discovery of dozens of new faint objects. These objects are among the oldest, faintest (with absolute magnitudes $M_{V}\gtrsim -7.7$), and most metal poor $\mathrm{[Fe/H]} \lesssim-2.2$ stellar systems known. In the case of the Ultra Faint Dwarfs (UFDs), they rank among the most dark-matter-dominated galaxies, with $M_{\odot}/L_{\odot} > 100$  \citep{Simon_2019}. These extremely faint galaxies are believed to be formed within some of the earliest halos to have collapsed, and likely formed generations of stars in quick succession before being quenched in the epoch of reionization (\citealp{Brown_2014,Sacchi_2021}). The dark matter halos that host some UFDs may have held sufficiently deep gravitational potential wells to retain supernovae ejecta, preserving a fossil record of the chemical enrichment of these faint galaxies (\citealp{Bovill_2009,Willman_2012,Frebel_2012}). Such conditions of formation and early evolution make these galaxies pristine laboratories for the study of the nature of dark matter.

The UFDs are expected to be the most numerous class of galaxies in the universe. However, their extremely faint luminosities and diffuse morphology make their detection a challenging endeavor. Only with the advent of digital surveys like the Sloan Digital Sky Survey (SDSS;\citealt{York_2000}), the Panoramic Survey Telescope and Rapid Response System 1 survey (PS1; \citealt{Chambers2016}), the VLT Survey Telescope ATLAS survey (\citealt{Shanks_2015}), the Dark Energy Survey (DES; \citealt{collaboration2005dark}), the Hyper Suprime-Cam Subaru Strategic Program survey (HSC SSP; \citealt{Aihara_2018}) and the DECam Local Volume Exploration survey (DELVE; \citealt{Drlica-Wagner_2021}) did these faint objects start to be detected. The number of confirmed and candidate UFDs stands around 60, with a recent accelerated pace of discovery, yielding more than 10 new objects being discovered in the last few years (e.g., \citealp{Homma_2019,Homma_2024,Cerny_2021,Cerny_2023,Smith_2023,Gatto_2024,Tan_2026}).

These surveys have also revealed a previously unknown population of compact Milky Way halo stellar systems with absolute magnitudes $M_{V}\gtrsim -3$, azimuthally averaged half-light radii $r_{1/2} < 15$ pc, and heliocentric distances$D_{\odot} > 15$ kpc (e.g., \citealp{Fadely_2011,Munoz_2012,Balbinot_2013,Koposov_2017,Torrealba_2019,Mau_2020}). These compact stellar systems have commonly been classified as ultra-faint halo star clusters based on their smaller sizes, spherical stellar density distributions, and lower luminosities relative to the known dwarf galaxies population. In this scenario, these clusters may have formed within low-mass galaxies that accreted onto the Milky Way, as has been proposed for $\sim40-60\%$ of the classical globular clusters (\citealp{Forbes_2010,Massari_2019,Belokurov_2024}). On the other hand, these compact satellites could also be dwarf galaxies: recent semi-analytical models of the Milky Way satellite population have predicted that a significant fraction of the known compact stellar systems could in fact be UFDs (\citealp{Viraj_2022,Ahvazi_2025}). Moreover, recent spectroscopic observations have provided evidence that some of these compact satellites are particularly metal-poor ($\mathrm{[Fe/H]<=-2.5}$) and/or show tentative kinematic signatures of dark matter, as expected from the faintest galaxies (\citealp{Smith_2023,Simon_2024,Cerny_2026a,Cerny_2026b}).

A complete (or nearly so) census of these ultra-faint stellar systems inhabiting the halo might be reached with next generation deep and wide photometric surveys, such as the Legacy Survey of Space and Time (LSST, \citep{Ivezic_2019}). Equally important for our understanding of the nature of these stellar systems and their origin within the context of the formation of a galaxy like our own is to improve upon their distance, metallicity, age, and phase space information. In this work, we present deeper Gemini Multi-Object Spectrograph data from Gemini South (GMOS-S) photometry for two faint halo objects, DELVE 6 and Reticulum III. The nature of both systems is still not established beyond doubt, although the first was classified as an FHC, the nature of this object is still undetermined, while Ret III seems to be a UFD satellite. In Section ~\ref{sec:reduc}, we present the deeper data obtained for them (compared to the discovery data), including photometric calibration and data quality assessment. In Section ~\ref{sec:methodology}, we present the methodology used in our analysis. In Section ~\ref{sec:results}, we present our analysis for each of the systems studied. Finally, in Section \ref{sec:summary}, we present our summary of results and concluding remarks.


\section{Deep Imaging of the Objects with Gemini/GMOS-S} \label{sec:reduc}

\begin{deluxetable*}{cccc}
\digitalasset
\tablewidth{0pt}
\tablecaption{Observational information on the targets \label{tab:obs}}
\tabletypesize{\scriptsize}
\tablehead{\colhead{Object} & \colhead{Exposure Times} & \colhead{Dates} & \colhead{Adopted Magnitude Limit}}
\startdata
DELVE 6 & $(g)$: 18 $\times$ 200 s; $(r)$: 11 $\times$ 200 s & $(g)$:2023-01-20,2023-01-22; $(r)$:2023-01-22 & $g_{0}$=24.91; $r_{0}$=24.72 \\ 
Reticulum III & $(g)$: 38 $\times$ 160 s; $(r)$: 18 $\times$ 160 s & $(g)$:2025-02-01; $(r)$:2025-01-02,2025-01-05 & $g_{0}$=26.04; $r_{0}$=25.49  \\ 
Reticulum III - West  & $(g)$: 38 $\times$ 140 s; $(r)$: 18 $\times$ 140 s & $(g)$:2025-01-04,2025-01-24; $(r)$:2024-12-21 & $g_{0}$=26.07; $r_{0}$=25.37  
\enddata
\end{deluxetable*}

We obtained follow-up imaging of DELVE 6 and Reticulum III with the \textit{Gemini South Multi-Object Spectrograph}, GMOS-S (\citealp{Davies_1997,Hook_2004}) on the 8.1-m Gemini South Telescope. Spatial binning was 2x2 pixels, corresponding to 0.16" scale. Observations took place in early 2022 for DELVE 6 and from late 2024 to early 2025 for Reticulum III. For DELVE 6, all images are centered on the object; for Reticulum III, images were centered on the object and on a control field about half a degree west of the center of the object. As Gemini operates on a queue, we did not collect our own flat and bias frames; instead, we used the available flat and bias frames taken around the dates of the observations. Our aim was to reach a signal-to-noise ratio of 5 
The exposure times, dates of observation, and adopted magnitude limits are shown in Table \ref{tab:obs}. The magnitude limits quoted correspond to 30\% completeness level, based on experiments with artificial stars (see Section ~\ref{data_reduction}).

 \subsection{GMOS-S Data reduction and Photometry}\label{data_reduction}
The reduction of the science images was performed using the DRAGONS Data Reduction Software \citep{Labrie_2023} and followed standard procedures, including overscan and residual bias subtraction, image trimming, and flat fielding according to filter. We used master bias and master flat images for each band, $g$ and $r$, created (as coadds) from the bias and flat images that accompanied the proposal data. We also obtained the Bad Pixel Masks for the GMOS-S CCDs taken from the Gemini archive. Next, we created a coadded image of all science images, both g and r, to be used for the detection of sources. We call it the detection image. We also coadded images of each band separately for the photometry, as explained below.

The photometry was performed with the \texttt{IRAF} distribution of \texttt{DAOPHOT} \citep{Stetson_1987}. The detection image was used to find sources with the \texttt{DAOPHOT} routine Daofind, with the sources full width at half maximum set at $6.0$ pixels (0.9 arcsec), and using a threshold of 6$\sigma$ above the background for the detection of the sources. Other scale and threshold values were tried, and the final choice was based on visual inspection of objects found, especially at the faintest levels. The background for source detection was also interactively measured on the coadd using various positions across the image. 

With this first list of sources, we carried out aperture photometry using the routine PHOT, again on the detection  image. We used different apertures and estimated the sky in annuli beyond the largest aperture. A preliminary zero-point of 25 mag was adopted. We then created a point spread function (PSF) model based on a Moffat function with $\beta=2.5$, using the \texttt{IRAF} routine \texttt{PSF}. The PSF template was created with 10-15 bright, isolated, and non-saturated stars in each detection image. We applied this PSF model to fit all detected sources using the routine AllStar. We used the \texttt{DAOPARS} parameter $varorder = 1$ to account for the ellipticity seen in the PSF residuals. To ensure the quality of the detection, the good values for the data were restricted to the range $0 < pixel~signal(ADU) < 120000$. 
The detection routine was then repeated in the subtracted image resulting from this first run of AllStar, with the goal of detecting fainter sources originally hidden in the PSF of bright sources. The two lists of sources were then combined. Using this combined list of sources, aperture, PSF, and \texttt{AllStar} photometry were carried out separately in the coadded images of bands $g$ and $r$. The parameters used in this filter dependent photometry turned out to be similar to those adopted for detection. In order to clean the stellar sample from spurious or extended sources, we applied cuts in the \texttt{DAOPHOT} indices $\chi$ and $sharp$: $\chi < 3$ and $-0.5 < sharp < 0.7$. 

To calibrate the instrumental magnitudes obtained with GMOS-S, we used DELVE DR2 \citep{Drlica-Wagner_2022} for the DELVE 6 data and DES DR2 \citep{Abbott_2021} for the Reticulum III data. The first step was to convert the CCD coordinates of the objects in our GMOS-S coadds to equatorial coordinates using the linear astrometry model parameters given in the image headers. Then, the objects in the GMOS-S data were matched with the objects in the DELVE DR2 and DES DR2 data, creating a list of all the objects that are within $1"$ of each other. In doing so, a small offset was applied to the GMOS RA and DEC to correct for systematic errors due to non-linear effects or telescope pointing errors. 

With this initial sample in common between GMOS and DELVE DR2, cut at $g \leq 23.0$ for the DECam data and $g \leq 25.0$ for the GMOS data, so as to avoid too low signal-to-noise data, especially in the shallower DECam data, we carried out photometric calibration, according to 

$$g = g_{inst} + a (g-r) + b$$

$$r = r_{inst} + c (g-r) + d$$

where the \textit{inst} subscript corresponds to the instrumental magnitudes based on the preliminary zero point, $a$ and $c$ represent the color correction term for the respective band, and $b$ and $d$ represent the corrections for both the zero point and airmass terms during the observations. With this first calibration pass, we checked for sources with high $g-g_{inst}$ or $r-r_{inst}$ residuals. We applied a 2-$\sigma$ clipping on the calibration sample to eliminate these outliers, that may be still low signal-to-noise sources, or positional mismatches. We then redid the calibration process using only the objects that passed the sigma clipping to obtain the final coefficients of calibration for the GMOS-S data. 

To obtain the coefficients, we used matrix analysis:

$$M = T \times C$$

where $M$ is a column matrix with N lines, where N is the number of calibration stars, each line containing the magnitude difference $g - g_{inst}$ (or $r-r_{inst}$). T is a Nx2 matrix, whose first (second) column contains the DECam colors of the calibrating stars (a sequence of ones). And finally, C is the coefficient matrix:

$$ C = \begin{pmatrix}
a ~ \\
b ~ \\
\end{pmatrix}$$

or equivalently for the calibration of the r magnitudes.

We solved for C by computing the left inverse matrix of T and multiplying it by M.

Once we find the best fitting calibration coefficients, we apply the calibration equations above  to all GMOS-S stars with measured magnitudes in both g and r. Because the calibration equation involves DECam colors, we use an iterative approach to determine the final color of each star. We start with the instrumental $g_{inst} - r_{inst}$ value, compute initial g and r magnitudes, and therefore a new color to be used in the 2nd iteration. The process is repeated until color convergence within 0.01 mag. 

Photometric uncertainties are estimated using the \texttt{IRAF} \texttt{DAOPHOT} routines. However, to account for residual systematic differences between DECam magnitudes and GMOS-S calibrated magnitudes, we adopt a photometric error floor of 0.03 mag for all GMOS-S magnitudes reported in this work. This error floor primarily affects the brightest stars in each object, for which the formal photometric uncertainties are smaller, whereas electron shot noise dominates the uncertainties of fainter sources.

To determine the completeness of our GMOS-S data, we performed artificial star tests. In each iteration of the completeness test, $60$ artificial stars were injected into each coadded image. This process was repeated $90$ times, resulting in a total of $5400$ artificial stars per $0.5$ mag interval, spanning magnitudes from $19.0$ to $27.0$ mag. This corresponds to approximately $85000$ artificial stars per coadded image in each band, with magnitudes expressed in the instrumental GMOS-S system. In Table \ref{tab:obs}, we report the magnitude corresponding to the  $30\%$ completeness limit. These values were calculated after applying the same photometric cuts used in our structural and isochrone-fitting analyses.

\section{Structural and Stellar Population Fit}\label{sec:methodology}
The morphological and stellar population properties of the two objects were analyzed through maximum-likelihood methods.  
We applied a slightly modified version of the dwarf galaxy structural fitting code presented by \citealt{Simon_2021}, which is a binned Poisson maximum-likelihood procedure based on the formalism presented in Appendix C of \citealt{Drlica-Wagner_2020}. The process involved in the parameter estimation consisted of five main steps for each object: (1) creation of a binned coverage mask defining the useful area of the images; (2) selecting a sample of probable member stars that fall inside a selection region in the color-magnitude diagram (CMD) for each coadded image, followed by an initial structural fit that yields a membership probability for each star; (3) using the results of the initial fitting, isochrone-fitting was carried out for each object; (4) a final structural fit was performed on the sample of stars that are consistent with the best-fitting isochrone; and (5) determining the absolute magnitude and stellar mass of the objects. We describe each step in detail in the subsections below.

For both objects, we tested our fitting methods, both structural and isochronal, with synthetic objects and CMDs generated to resemble the GMOS-S data that we present in this work.

\subsection{Coverage Mask Definition}
\begin{figure*}
\gridline{
\fig{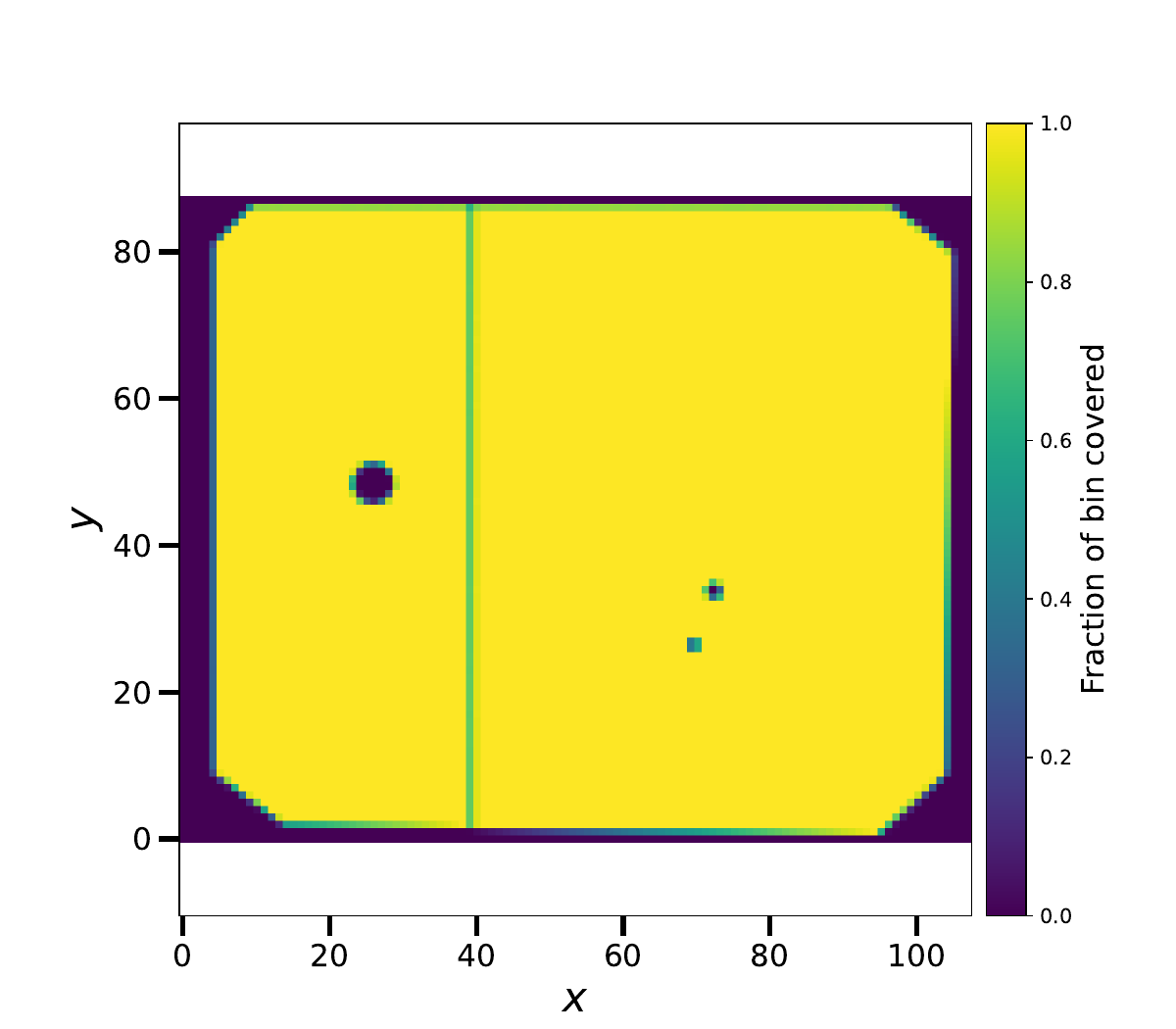}{0.48\textwidth}{(a)}
\fig{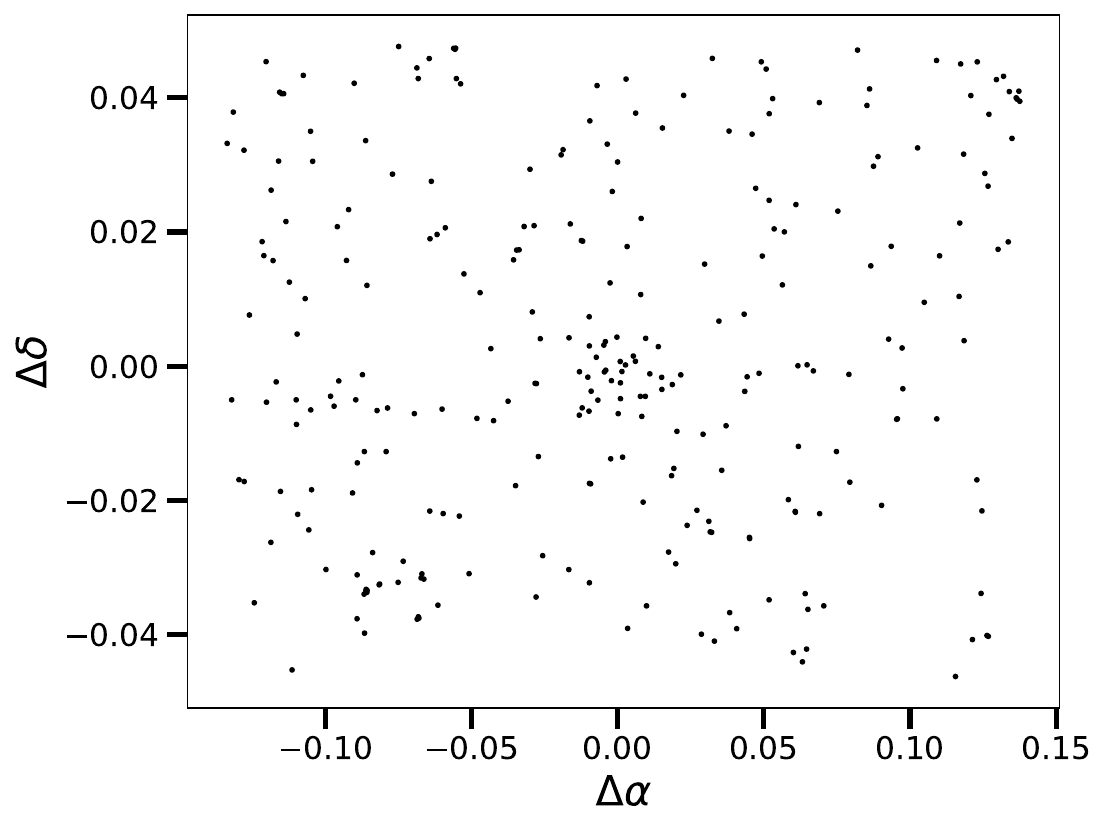}{0.49\textwidth}{(b)}
}
\gridline{
\fig{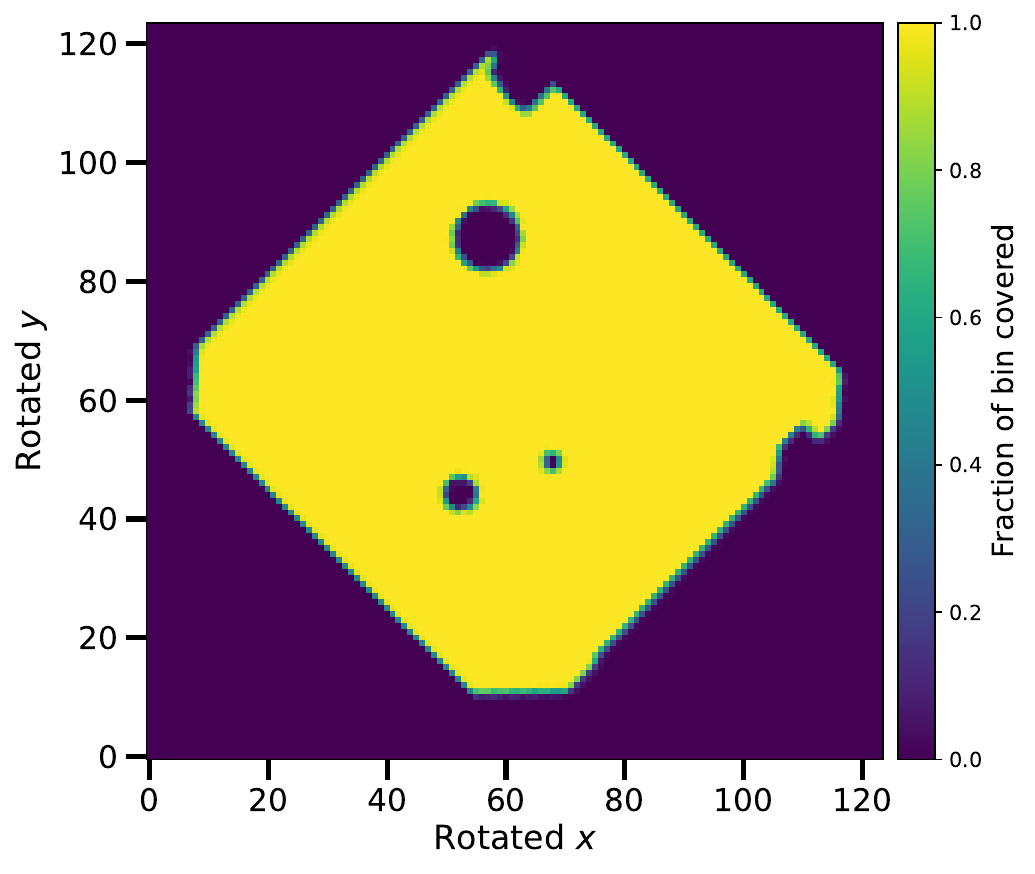}{0.48\textwidth}{(c)}
\fig{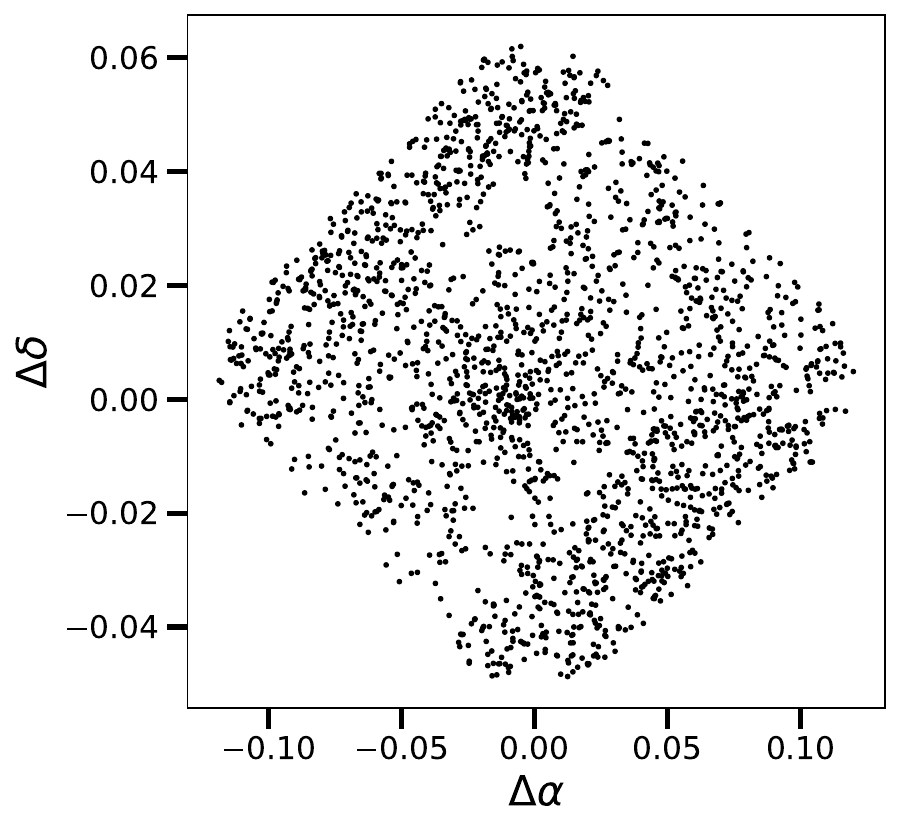}{0.44\textwidth}{(d)}
}
\caption{(a): Coverage mask showing the usable fraction of each bin in the DELVE 6 image. (b): Spatial distribution of all sources in the DELVE 6 data. (c): Coverage mask showing the usable fraction of each bin in the Reticulum III image. (d): Spatial distribution of all sources in the Reticulum III data.}
\label{fig:masks}
\end{figure*}

For each object, as well as for the field west of Reticulum III, we began by defining a full-resolution coverage mask on the coadded GMOS-S images produced by DRAGONS. Pixels within the imaging region were assigned a value of one, while pixels outside the usable region were assigned a value of zero. We then visually identified bright, saturated stars in the images and masked the corresponding regions. Because the Hubble Space Telescope data used in \citealt{Simon_2021} have higher resolution, we adopted the slightly modified masking procedure described in \citealt{Cerny_2023b}. Finally, we binned the full-resolution mask into 25×25-pixel bins, assigning to each bin the appropriate coverage fraction equal to the fraction of useful pixels within that bin. The coverage masks are presented in Figure \ref{fig:masks}, along with the spatial distribution of all point-sources, both for DELVE 6 (top row) and Reticulum III (bottom row).

\subsection{Initial Structural Fitting}
For the initial structural fitting, we selected stars that fall inside a box defined in the CMD for both objects and the control field. 
Besides, we only included stars above the 30$\%$ completeness threshold. For the analysis of Reticulum III, we adopted the completeness limit of the control field in order to avoid underestimating the background density, as photometry in this image is shallower than that centered on the object. With the coverage mask applied and the initial stellar sample defined, we performed a binned Poisson maximum-likelihood \citep{Simon_2021} to each object assuming a Plummer density profile \citep{Plummer1911}. We used the Markov Chain Monte Carlo (MCMC) sampler \texttt{EMCEE} \citep{Foreman_Mackey_2013} and ran it on the selected stars, with 80 walkers and 35000 steps, discarding the first 15000 steps. The free parameters used in common for both objects were the number of observed stars, the X and Y centroid coordinates (in pixels) and the extension/semi-major axis (in pixels). Based on prior knowledge, for Reticulum III we assumed an elliptical Plummer density profile, adding the ellipticity ($\epsilon$) and the position angle (in the image plane) as free parameters. For DELVE 6, we assumed a circular Plummer density profile. 

As for field star subtraction, the single DELVE 6 GMOS-S field has a small FOV (5.5'$\times$5.5'), making it difficult to define a suitably large control region. In this case, we let the background density ($\Sigma_{bg}$; in stars per bin) vary as a free parameter in the fit. In the case of Reticulum III, the background density was taken as constant, with its value equal to the density of the control stars that pass the same cut applied for Reticulum III.

The results of this first structural fit were used as an estimate of the probability of each star being a member of the object, based only on the distance from the star to the most likely centroid coordinates. This probability was determined for each star as follows;

$$P_{i} = \frac{ \Sigma_{obj}(r_{i})}{\Sigma_{bg} + \Sigma_{obj}(r_{i})}$$

where $\Sigma_{obj}(r_{i})$ is the profile density, described by the fit to the density profile and evaluated at the radial position of the star relative to the center of the object (in the case of Reticulum III, this was the elliptical radius). $\Sigma_{bg}$ is the background density.

With this probability, we used the isochrone fitting method described below to determine the age and metallicity of each object.  

\subsection{Isochrone Fitting} \label{iso}

The isochrone fitting was performed following the method described in \cite{Pieres_2016}. In the process of isochrone fitting, the free parameters were the age and metallicity of DELVE 6. 

To determine the age and metallicity of DELVE 6, we again used the EMCEE \citep{Foreman_Mackey_2013} MCMC sampler and a BaSTI \citep{Pietrinferni_2021} isochrone grid, with ages between $10 \leq \tau \leq 13.8$, and metallicities between $-3.20 \leq \mathrm{[Fe/H]} \leq -1.5$. The isochrones used for this fitting process are alpha enhanced $\alpha = +0.4$, as appropriate for halo stellar systems. We ran the MCMC sampler on the stars with a membership probability $P_i > 0.05$, with 200 walkers and 2000 steps, discarding the first 600 steps.

In each step, we computed the Gaussian likelihood that a given isochrone is the correct one describing this set of stars. We first determined the distance of star $i$ to the isochrone $j$, $d_{ij}$. This is the minimum distance of the star in the $M$-dimensional photometric space, in this case the 2D space of the $g$ and $r$ magnitudes, to the isochrone: 

$$d_{ij}^{2} = min \left[ \sum_{l=1}^{M} \left( \frac{m_{li}-m_{lj}}{\sigma_{m_{li}}} \right)^{2} \right]$$

where the sum is over all photometric bands, $m_{lj}$ is the closest isochrone magnitude in band $l$ to the observed magnitude of the star $i$, $m_{li}$ is the magnitude of this $i$ star in the  band $l$, and $\sigma_{m_{li}}$ is the uncertainty in $m_{li}$. 


To avoid numerical limitations, we interpolate the isochrone points when determining $d_{ij}$, instead of using the discrete set of isochrone points. 

The probability that the star $i$ is taken from the isochrone model $j$ is given by 

$$P_{ij} = \frac{1}{(2\pi)^{\frac{M}{2}}}\left( \prod_{l=1}^{M}\frac{1}{\sigma_{m_{li}}} \right) exp \left( \frac{-d_{ij}^{2}}{2} \right)$$


and the logarithmic likelihood that the set of $N$ stars are drawn from the isochrone model $j$ can then be written as

$$log \mathcal{L}_{j} = \sum_{i=1}^{N} log(P_{ij}) + \sum_{i=1}^{N} log(P_{i})$$

where in the expression above, each star is weighted by the probability $P_i$, of being a member of the object. 

\subsection{Final Structural Fitting}

Based on the results of the isochrone fitting, we carried out a final structural fitting for both objects. This fitting is the same as the initial fitting, but the data sample is improved by selecting the stars that passed the quality cut described in Section \ref{data_reduction}, and whose color is consistent with the best-fit isochrone resulting from the fitting process in Section \ref{iso}, within $|\Delta (g - r)| \leq \sqrt{0.07^{2} + \sigma^{2}_{g} + \sigma^{2}_{r}}$, where $|\Delta (g - r)|$ is the modulus of the color difference between each star and the best-fit isochrone; $\sigma_{g}$ and $\sigma_{r}$
are the photometric errors of the stars in the respective bands. 

We also tested the final structural fit using a selection cut based on the likelihood from the best-fit isochrone. The resulting structural parameters were similar to those obtained using the simpler cut adopted in this work. This alternative approach has the disadvantage that the isochrone fit does not include the horizontal branch, and it therefore may exclude genuine member stars belonging to this evolutionary phase. 

\begin{deluxetable}{cccc}
\digitalasset
\tablewidth{0pt}
\tablecaption{DELVE 6 Properties \label{tab:DELVE6}}
\tabletypesize{\scriptsize}
\tablehead{\colhead{Parameter} & \colhead{Literature Value $^{a}$} & \colhead{This Work Value} & \colhead{Units}}
\startdata
$\alpha_{2000}$ & $33.070^{+0.003}_{-0.004}$ & $33.068^{+0.001}_{-0.001}$ & deg \\
$\delta_{2000}$ & $-66.056^{+0.002}_{-0.002}$ & $-66.055^{0.001}_{0.001}$ & deg \\
$r_{h}$  & $0.43^{+0.18}_{-0.12}$ & $0.34^{+0.08}_{-0.06}$ & arcmin \\
$r_{1/2}$  & $10^{+4}_{-3}$ & $7.98^{+2.12}_{-1.37}$ & pc \\
$M_{V}$  & $-1.5^{+0.4}_{-0.6}$ & $-1.6^{+0.5}_{-0.6}$ & mag \\
$M_{*}$ & --- & $840^{+82}_{-77}$ & $M_{\odot}$ \\
$\tau$  & $> 9.8$ & $> 11.64$ & Gyr \\
$$[Fe/H]$$  & $< -1.17$ & $ < -2.31$ & dex \\
$(m-M)_{0}$  & $19.51^{+0.04 ~ b}_{-0.12}$ $^{0.1 ~ c}_{0.1}$ & ... & mag \\
$D_{\odot}$  & $80^{+2 ~b}_{-4}$ $^{+4 ~ c}_{-4}$ & ... & kpc \\
$E(B-V)$  & 0.036 $^{d}$ & ... & mag
\enddata
\tablenotetext{a}{From \citealt{Cerny_2023c}}
\tablenotetext{b}{Statistical Uncertainties}
\tablenotetext{c}{Systematic Uncertainties}
\tablenotetext{d}{Mean extinction of all sources within $2r_{half}$ of the center of the objects in the \citep{Schlafly_2011} dust maps.}
\end{deluxetable}

\begin{deluxetable}{cccc}
\digitalasset
\tablewidth{0pt}
\tablecaption{Reticulum III Properties \label{tab:RetIII}}
\tabletypesize{\scriptsize}
\tablehead{\colhead{Parameter} & \colhead{Literature Value $^{a}$} & \colhead{This Work Value} & \colhead{Units}}
\startdata
$\alpha_{2000}$ & $56.36$ & $56.359^{+0.002}_{-0.002}$ & deg  \\
$\delta_{2000}$ & $-60.45$ & $-60.457^{+0.002}_{-0.002}$ & deg \\
$r_{h}$  & $2.4^{+0.9}_{-0.8}$ & $2.25^{+0.25}_{-0.21}$ & arcmin \\
$r_{1/2}$  & $64^{+24}_{-24}$ & $59.12^{+7.20}_{-9.15}$ & pc \\
$\epsilon$  & $< 0.4$ & $<0.28$ & ... \\
$M_{V}$  & $-3.3^{+0.3}_{-0.3}$ & $-3.4^{+0.2}_{-0.2}$ & mag \\
$M_{*}$ & --- & $3511^{+132}_{-121}$ & $M_{\odot}$ \\
$\tau$  & ... & $> 12.49$ & Gyr \\
$$[Fe/H]$$  & ... & $-1.75^{+0.13}_{-0.07}$ & dex \\
$(m-M)_{0}$  & $19.81^{+0.31}_{-0.31}$ & $19.78^{+0.02}_{-0.15}$ & mag \\
$D_{\odot}$  & $92^{+13}_{-13}$ & $90.4^{+0.8}_{-6.1}$ & kpc \\
$E(B-V)$  & 0.042 $^{b}$ & ... & mag
\enddata
\tablenotetext{a}{From \citealt{Drlica-Wagner_2015}}
\tablenotetext{b}{Mean extinction of all sources within $2r_{half}$ of the center of the objects in the \citep{Schlafly_2011} dust maps.}
\end{deluxetable}

\subsection{Absolute Magnitude and Stellar Mass determination}

To estimate the absolute magnitude of DELVE 6, we followed a procedure similar to that described in \citealt{Martin_2008} and \citealt{Martin_2016}. We simulated a high number of stars, around 100,000, to create a high signal-to-noise ratio CMD.

The initial mass of each generated star is given by the value of $m$ that satisfies the equation

 $$n \int_{m_{i}}^{m_{f}} \xi (m) dm - \int_{m_{i}}^{m} \xi (m) dm = 0$$
    
 where $n$ is a random number generated uniformly in the interval [0,1], $\xi (m)$ is the Kroupa initial mass function \citep{Kroupa_2002}, $m_{i}$ is the lowest mass in the chosen isochrone mass range and $m_{f}$ is the highest mass in the chosen isochrone mass range. Next, we perform the interpolation of the mass $m$ of the generated star with the chosen isochrone to obtain the absolute magnitudes in different bands. We also include a fraction of binary stars to the generated stars; this procedure is made by summing the flux of a new star generated with the same method described above, to the flux of a previously generated star.

We also include the extinction $E(B-V)$ from the dust maps from \citealt{Schlafly_2011} 
 in the generated stars, which can be converted to the spectral bands $g$ and $r$ by equations; $A_{V} = 3.1 E(B-V)$, $A_{g} = 1.198 A_{V}$ and $A_{r} = 0.837 A_{V}$ (\citealt{Cardelli_1989,Gordon_2003}).




The values of extinction $A_{g}$ and $A_{r}$ are then added to the respective bands. We then add the distance modulus to the absolute magnitudes, obtaining the apparent magnitude of the generated stars. We added Gaussian photometric uncertainties to the apparent magnitudes based on the observed uncertainties.

With this `` Master CMD '' we can estimate the absolute magnitude and stellar mass of an object by selecting random stars from this Master CMD until the number of stars that fall inside a selection box is equal to the number of observed member stars ($N_{*}$) of the object. By summing the flux of all selected stars, whether they fall inside the selection box or not, the apparent magnitude of the object is obtained. By correcting for the distance modulus and extinction, the absolute magnitude in the observed bands of the object is acquired. Finally, using the conversion equations from \citealt{Abbott_2021}, we convert the absolute magnitudes to the $V$ band. By summing the mass of all selected stars, the stellar mass of the object is obtained. We then repeat this process 1000 times and use the median of the obtained absolute magnitudes as the value of the absolute magnitude for the object.

\section{Results}\label{sec:results}

In the following subsections, we present the results obtained in this work for each object in greater detail. We begin by discussing the properties of DELVE 6, and then those of Reticulum III.

\subsection{DELVE 6}\label{subsec:DELVE6}
\begin{figure*}
\gridline{
\fig{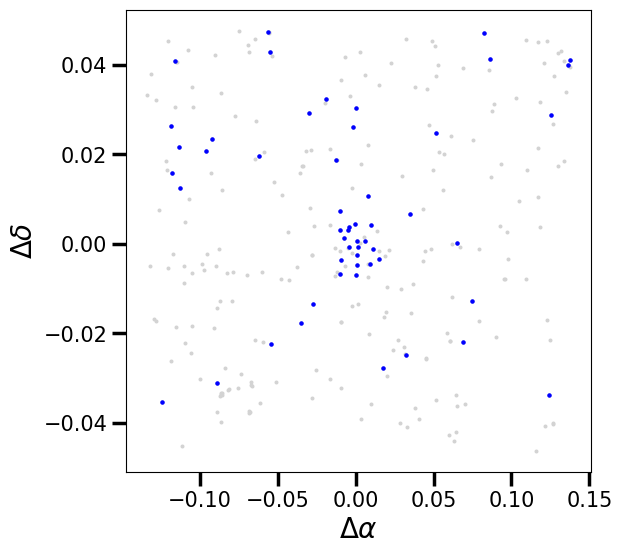}{0.5\textwidth}{(a)}
\fig{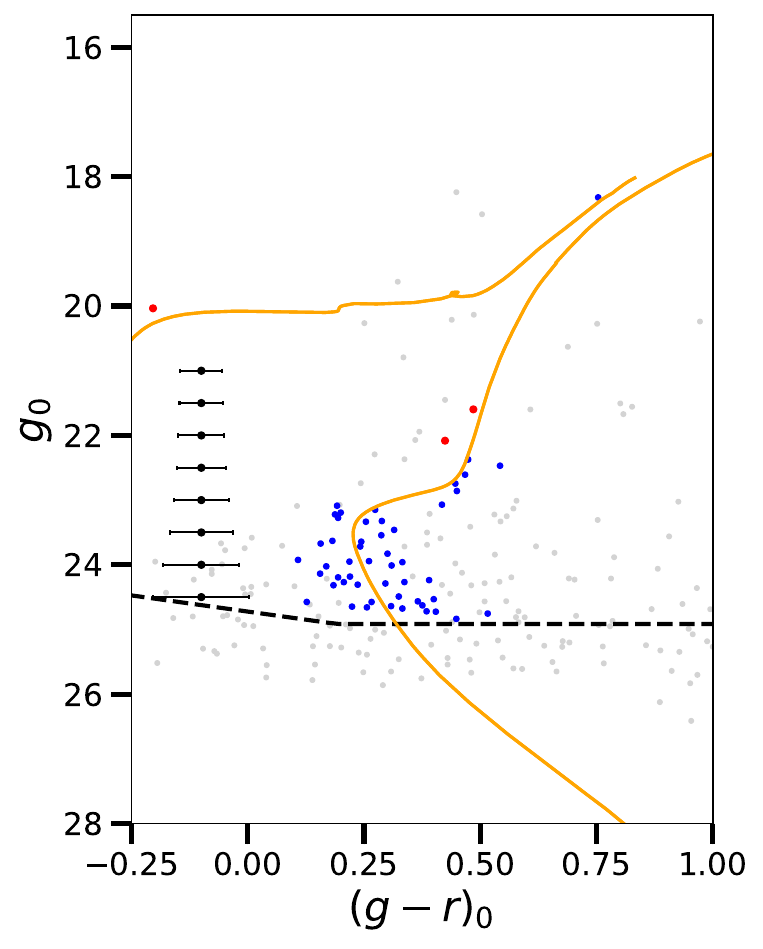}{0.3568\textwidth}{(b)}
}
\caption{(a): On-sky map of all sources used in the structural fit to DELVE 6, the stars in blue are the most likely members according to their position on the sky and on the CMD plane. (b): CMD of DELVE 6, with the same stars and colour code as in the previous panel. The red dots represent the GAIA confirmed memeber stars.}
\label{fig:DELVE6_plots}
\end{figure*}

\begin{figure}
\plotone{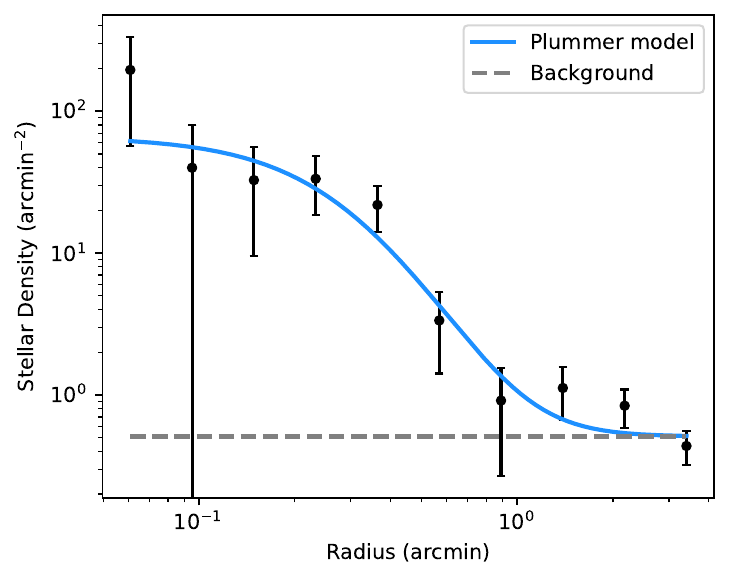}
\caption{Radial profile of isochrone-filtered stars centered on DELVE 6, including only stars above the magnitude limit. Black circles show the binned radial number density. The best-fit Plummer model is shown as a solid blue curve, and the background field surface density is depicted as a gray dashed line.}
\label{fig:DELVE_dens}
\end{figure}

For DELVE 6, we fitted the half-light radius, the center coordinates, and the total number of stars in the structural fit. For this object, the field density was treated as a free parameter in the structural fit. It is anti-correlated with the total number of member stars: the higher the field density, fewer inferred member stars.
Given the compact and nearly circular morphology of this object, we adopted a circular Plummer density profile \citep{Plummer1911}. A fit using an elliptical Plummer profile yields consistent values for the half-light radius, center coordinates, and background density. The radial density profile is shown in Figure \ref{fig:DELVE_dens}
.
In the isochrone fitting, we fixed the distance modulus using the spectroscopically confirmed horizontal-branch member star and fitted only the age and metallicity. 
The isochrone magnitudes are already displaced by a distance modulus of $(m-M)_{0}=19.51$ and a reddening of $E(B-V)=0.036$, with both values already obtained in \citealt{Cerny_2023c}. The extinction $E(B-V)$ values for both objects in this work are calculated from the mean value of all DELVE DR2 sources within a $3'$ radius around the centroid of each system. 

The results of our analysis indicate that DELVE 6, as presented in Table ~\ref{tab:DELVE6} is consistent with the population of ultra-faint compact satellites in the Milky Way halo. This object is compact, with a half-light radius of $r_{1/2} = 7.98^{+2.12}_{-1.37}$ pc; old, with an age $\tau > 11.64$ Gyr; metal-poor, with $[\mathrm{Fe/H}] < -2.31$; and faint, with an absolute magnitude $M_V = -1.63^{+0.46}_{-0.56}$. In the $M_V$–$r_{1/2}$ plane, DELVE 6 occupies the region populated by faint stellar cluster candidates and other ambiguous ultra-faint systems.

The GMOS-S photometry of DELVE 6, shown in the CMD in Figure~\ref{fig:DELVE6_plots}, reaches $g_0 = 24.91$, which is more than one magnitude deeper than the DELVE DR2 photometry used in the discovery of this object \citep{Drlica-Wagner_2022}. The CMD exhibits a marked paucity of red giant branch (RGB) stars, particularly at the bright end, which limits the constraints on the isochrone fitting. Nevertheless, despite the poorly constrained age and metallicity, the structural parameters are consistent between the initial fit—performed using a broad selection region in color–magnitude space—and the final, more restrictive fit. This demonstrates that the strong age–metallicity degeneracy does not significantly affect the structural analysis. More accurate estimates of the age and metallicity of DELVE 6 will require deep spectroscopic observations to confirm membership and better constrain the fitted models. 

In the discovery paper \citep{Cerny_2023c}, the possibility that DELVE 6 is a satellite of the SMC was discussed. More recently, spectroscopic analysis presented by \cite{Cerny_2026b} indicates an older stellar population, helping to break the degeneracy present in the discovery study. When considered together with the results obtained in this work, these findings suggest that DELVE 6 may be associated with an early population of stellar systems formed in the SMC. If confirmed, this scenario would be consistent with DELVE 6 representing one of the oldest known stellar systems potentially linked to the SMC.

\subsection{Reticulum III}\label{retiii}

\begin{figure*}
\gridline{
\fig{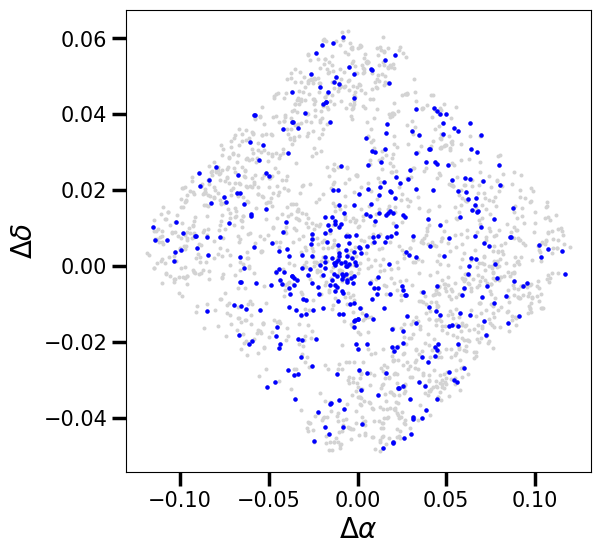}{0.5\textwidth}{(a)}
\fig{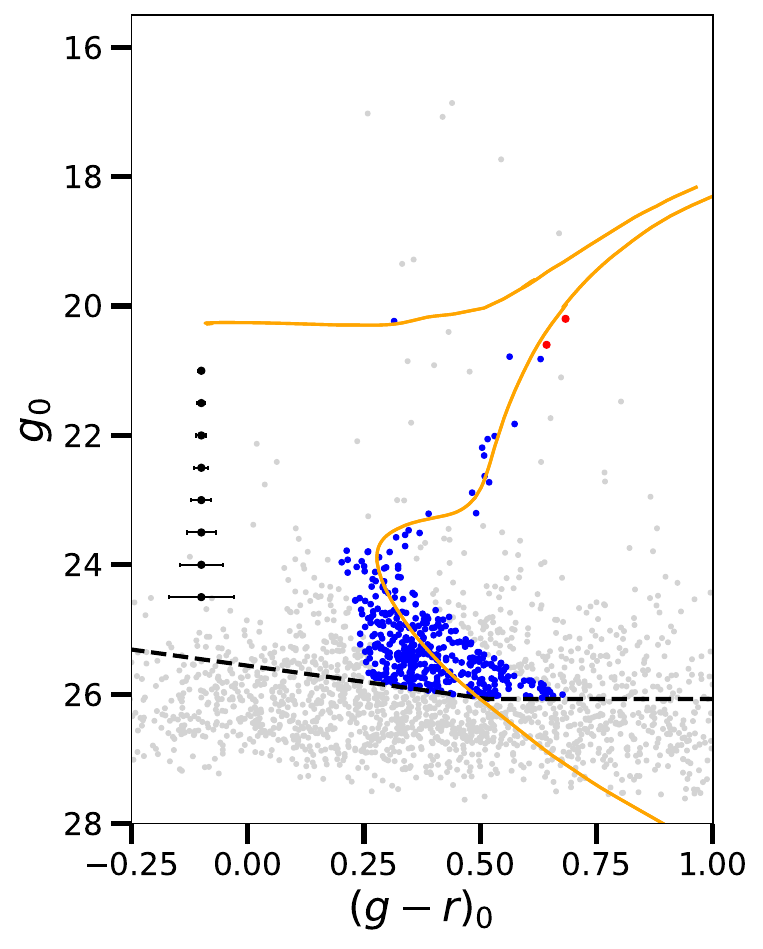}{0.368\textwidth}{(b)}
}
\caption{(a): On-sky map of all sources used in the structural fit to DELVE 6, the stars in blue are the most likely members according to their position on the sky and on the CMD plane. (b): CMD of DELVE 6, with the same stars and colour code as in the previous panel. The red dots represent the GAIA confirmed memeber stars.}
\label{fig:RETIII_plots}
\end{figure*}

For this object, we fitted the half-light radius, the center coordinates, the ellipticity, the position angle, and the total number of stars in the structural fit. Since GMOS-S photometry is available for a control field west of Reticulum III, we assumed a constant background density, equal to the stellar density measured in this control field. In the isochrone fitting, we fitted the age, metallicity, and distance modulus. In Table~\ref{tab:RetIII}, we present the results of our analysis of Reticulum III, together with the values reported in the discovery paper by \citealt{Drlica-Wagner_2015}. 

The results of our analysis indicate that Reticulum III is consistent with the population of ultra-faint dwarf galaxies (UFDs) in the Milky Way halo. This object is extended, with a half-light radius of $r_{1/2}=59.12^{+7.20}_{-9.15}$ pc; approximately round, with ellipticity $\epsilon < 0.28$; old, with an age $\tau > 12.49$ Gyr; metal-poor, with $[\mathrm{Fe/H}] = -1.75^{+0.13}{-0.07}$; and faint, with an absolute magnitude $M_V = -3.39^{+0.23}_{-0.22}$. It is located at a heliocentric distance of $D_{\odot} = 90.4^{+0.8}_{-6.1}$ kpc.  As explained in Section ~\ref{subsec:DELVE6} the extinction $E(B-V)$ values for both objects in this work are calculated from the mean value of all DELVE DR2 sources within a $3'$ radius around the centroid of each candidate.

Notice that \citealt{Fritz_2019}, using VLT/FLAMES spectroscopy, obtained a mean value of $\mathrm{\langle [Fe/H] \rangle = -2.81 \pm 0.29}$ for the metallicity for Reticulum III, with a dispersion of $\sigma_{\mathrm{[Fe/H]}} = 0.35^{+0.21}_{-0.09}$. This result is more metal poor than the value we derive from isochrone fitting, and was obtained from spectra of 3 member stars, 2 of which are the same stars with membership confirmation from GAIA data, highlighted later in this section.

Our GMOS-S photometry, shown in the color–magnitude diagram (CMD) in Figure~\ref{fig:RETIII_plots}, reaches more than 3 magnitudes deeper ($g_0 = 26.04$) than the DES photometry used in \citealt{Drlica-Wagner_2015}. We also cross-matched our catalog with Gaia DR3, identifying two stars classified as high-probability members in \citealt{Pace_2019}. These stars are shown as red points in the CMD in Figure~\ref{fig:RETIII_plots}. The inclusion of these two Gaia-confirmed members, together with the relatively large number of RGB stars in our deeper photometry, allowed us to obtain a more robust constraint on the metallicity of Reticulum III.

\begin{figure}
\plotone{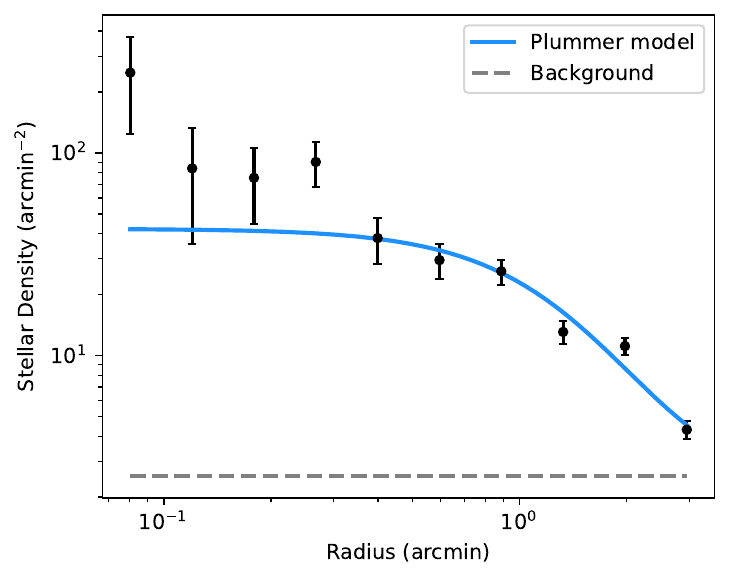}
\caption{Radial density profile of isochrone-filtered stars centered on Reticulum III, including only stars above the magnitude limit. Black circles show the binned radial number density. The best-fit Plummer model is shown as a solid blue curve, and the background field surface density is depicted as a gray dashed line.}
\label{fig:RETIII_dens}
\end{figure}

The radial density profile of Reticulum III is shown in Figure ~\ref{fig:RETIII_dens}. The best-fitting Plummer profile provides a reasonable description of the outer regions; however, the central region exhibits a somewhat higher stellar density than predicted by the model, a feature that is also apparent in the imaging data. While this central excess could be suggestive of denser cores in ultra-faint dwarf galaxies than expected in the $\Lambda \mathrm{-CDM}$ framework \citep{Sanchez-Almeida2025}, the significance and interpretation of this feature remain uncertain, and further investigation is required.

\section{Summary}\label{sec:summary}

\begin{figure}
\includegraphics[width=0.5\textwidth]{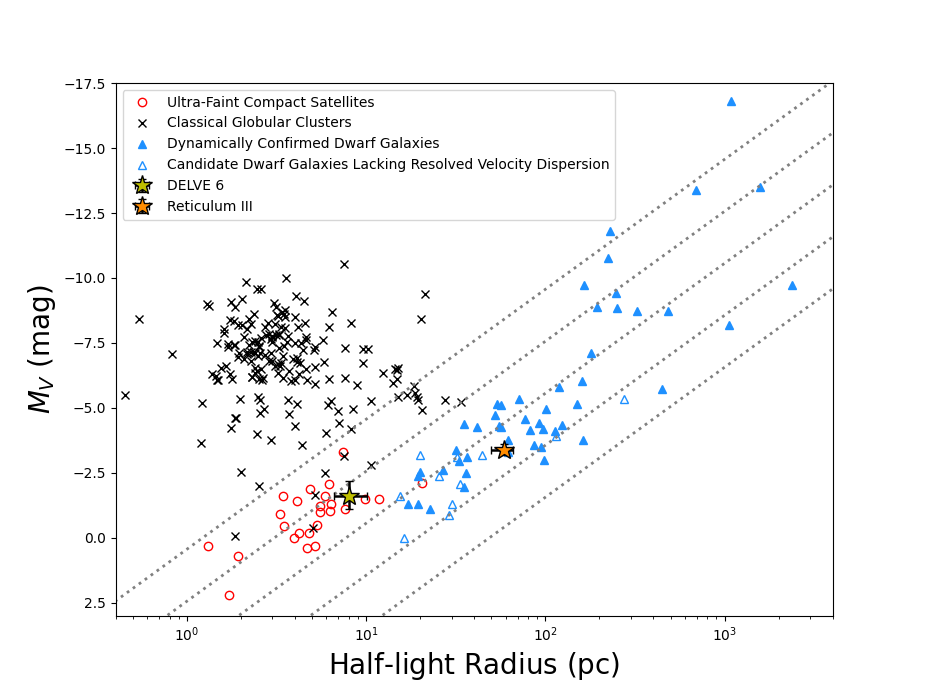}
\caption{V-band absolute magnitude plotted against half light radius (pc) for a variety of stellar systems found in the Galactic Halo, including Classical Globular Clusters marked as black crosses, recently discovered ultra-faint stellar objects marked as open red circles, and dwarf galaxies, most of which, but not all, spectroscopically confirmed (solid triangles). The two systems studied in this work are shown as well (stars with error bars). This Figure was made using data from Local Volume Database \citep{Pace2025}.}
\label{fig:MV_rhalf}
\end{figure}

We present a homogeneous reanalysis of the faint Milky Way halo systems DELVE 6 and Reticulum III based on deep Gemini/GMOS-S imaging.
The coadded photometry reaches ($S/N \simeq 5$)  $g = 24.91$, $r = 24.72$ for Delve 6 and $g =26.04$, $r = 25.49$ for Reticulum III, substantially deeper than the discovery data. Using binned Poisson maximum-likelihood structural modeling and MCMC-based isochrone fitting, we derive updated structural and stellar population parameters for both systems.

Our analysis confirms DELVE 6 as a compact, ancient, and very metal-poor stellar system, consistent with the population of ambiguous compact faint stellar systems in the Galactic halo. We measure a half-light radius of $r_{1/2}=7.98^{+2.12}_{-1.37}$ pc, improving the precision relative to previous work. The system is very faint, with $M_{V}=-1.88^{+0.47}_{-0.54}$ , and its stellar population is consistent with $\tau > 11.64$  Gyr and $[\mathrm{Fe/H}] < -2.31$. Although the color–magnitude diagram remains sparsely populated along the red giant branch, the structural parameters are stable against the age–metallicity degeneracy inherent to the isochrone fit. In the $M_{V} - r_{1/2}$ plane, DELVE 6 lies within the locus where the classification of these objects is not trivial. Its compact size and low luminosity support its classification as a candidate faint halo cluster; however, the possibility that DELVE 6 is a compact dwarf galaxy cannot be ruled out without assessment of its internal kinematics.

For Reticulum III, the deeper GMOS-S photometry yields significantly improved constraints. We measure a half-light radius of $r_{1/2}=59^{+7}_{-9}$ pc and constrain the ellipticity to $\epsilon < 0.28$. The system is faint ($M_{V}=-3.64^{+0.22}_{-0.21}$) and located at a heliocentric distance of $D_{\odot}=90.4^{0.8}_{-6.1}$kpc. We obtain a well-constrained metallicity, $[\mathrm{Fe/H}]=-1.75^{+0.13}_{-0.07}$, and find an old stellar population with $\tau > 12.49$ Gyr. The deeper photometry, which extends more than three magnitudes below the discovery data, resolves a well-defined red giant branch and main sequence, enabling a robust stellar population analysis. In the $M_{V} - r_{1/2}$ plane, Reticulum III occupies the region characteristic of ultra-faint dwarf galaxies. Its spatial extent, metallicity, and structural properties strongly favor its classification as an ultra-faint dwarf galaxy.

Even with the deeper GMOS-S photometry, we encounter limitations in the analysis of the objects. For DELVE 6, the dearth of RGB stars caused the isochrone fit to display broad posterior distribution functions, reaching the prior interval limits; this limitation could be overcome only with spectroscopy observations of DELVE 6, so as to better define system members and to better constrain the evolutionary models. For Reticulum III, we have the limitation of the $5'\times5'$ arcmin, which could be not covering the entire object. This problem will be resolved with the upcoming LSST \citep{Ivezic_2019} data, which will provide deeper and more homogeneous photometry for the entire southern celestial hemisphere in the following years It is expected to reveal hundreds of ultra-faint dwarf galaxies around the Milky Way and further beyond (e.g. \citealt{Hargis_2014,Trujillo_2021,Mutlu-Pakdil_2021,Manwadkar_2021})
The methods used in this work may be applied to the LSST data and to future follow-up data of faint Milky Way halo objects discovered in the LSST survey. 

\begin{acknowledgments}

\end{acknowledgments}
GM acknowledges CNPq/Brazil masters fellowship 132929/2025-2. BXS acknowledges CNPq/Brazil grant. The authors thank Clara Martinez-Vazquez, Alex Drlica-Wagner, Knut Olsen, David Nidever, Yumi Choi, Joanna Sakowska, Pol Massana, Andrew Pace, Guy Stringfellow, Burcin Mutlu-Pakdil, Ting Li, and Cliff Johnson for their contributions to the Gemini proposal for DELVE 6 (GS-2022B-FT-211).

During the preparation of this manuscript, the authors used ChatGPT to check spelling, grammar and improve overall readability. After using this tool, the authors reviewed, edited, and verified the content as needed and take full responsibility for the final published text.





%
\facilities{Gemini (GMOS-S)}

\software{\texttt{astropy} \citep{2013A&A...558A..33A,2018AJ....156..123A,2022ApJ...935..167A},  
          \texttt{emcee} \citep{Foreman_Mackey_2013}, 
          \texttt{Matplotlib} \citep{Hunter_2007},
          \texttt{Numpy} \citealp{Van_der_Walt_2011}
          }


\bibliography{sample701}{}

@ARTICLE{2022ApJ...935..167A,
       author = {{Astropy Collaboration} and {Price-Whelan}, Adrian M. and {Lim}, Pey Lian and {Earl}, Nicholas and {Starkman}, Nathaniel and {Bradley}, Larry and {Shupe}, David L. and {Patil}, Aarya A. and {Corrales}, Lia and {Brasseur}, C.~E. and {N{\"o}the}, Maximilian and {Donath}, Axel and {Tollerud}, Erik and {Morris}, Brett M. and {Ginsburg}, Adam and {Vaher}, Eero and {Weaver}, Benjamin A. and {Tocknell}, James and {Jamieson}, William and {van Kerkwijk}, Marten H. and {Robitaille}, Thomas P. and {Merry}, Bruce and {Bachetti}, Matteo and {G{\"u}nther}, H. Moritz and {Aldcroft}, Thomas L. and {Alvarado-Montes}, Jaime A. and {Archibald}, Anne M. and {B{\'o}di}, Attila and {Bapat}, Shreyas and {Barentsen}, Geert and {Baz{\'a}n}, Juanjo and {Biswas}, Manish and {Boquien}, M{\'e}d{\'e}ric and {Burke}, D.~J. and {Cara}, Daria and {Cara}, Mihai and {Conroy}, Kyle E. and {Conseil}, Simon and {Craig}, Matthew W. and {Cross}, Robert M. and {Cruz}, Kelle L. and {D'Eugenio}, Francesco and {Dencheva}, Nadia and {Devillepoix}, Hadrien A.~R. and {Dietrich}, J{\"o}rg P. and {Eigenbrot}, Arthur Davis and {Erben}, Thomas and {Ferreira}, Leonardo and {Foreman-Mackey}, Daniel and {Fox}, Ryan and {Freij}, Nabil and {Garg}, Suyog and {Geda}, Robel and {Glattly}, Lauren and {Gondhalekar}, Yash and {Gordon}, Karl D. and {Grant}, David and {Greenfield}, Perry and {Groener}, Austen M. and {Guest}, Steve and {Gurovich}, Sebastian and {Handberg}, Rasmus and {Hart}, Akeem and {Hatfield-Dodds}, Zac and {Homeier}, Derek and {Hosseinzadeh}, Griffin and {Jenness}, Tim and {Jones}, Craig K. and {Joseph}, Prajwel and {Kalmbach}, J. Bryce and {Karamehmetoglu}, Emir and {Ka{\l}uszy{\'n}ski}, Miko{\l}aj and {Kelley}, Michael S.~P. and {Kern}, Nicholas and {Kerzendorf}, Wolfgang E. and {Koch}, Eric W. and {Kulumani}, Shankar and {Lee}, Antony and {Ly}, Chun and {Ma}, Zhiyuan and {MacBride}, Conor and {Maljaars}, Jakob M. and {Muna}, Demitri and {Murphy}, N.~A. and {Norman}, Henrik and {O'Steen}, Richard and {Oman}, Kyle A. and {Pacifici}, Camilla and {Pascual}, Sergio and {Pascual-Granado}, J. and {Patil}, Rohit R. and {Perren}, Gabriel I. and {Pickering}, Timothy E. and {Rastogi}, Tanuj and {Roulston}, Benjamin R. and {Ryan}, Daniel F. and {Rykoff}, Eli S. and {Sabater}, Jose and {Sakurikar}, Parikshit and {Salgado}, Jes{\'u}s and {Sanghi}, Aniket and {Saunders}, Nicholas and {Savchenko}, Volodymyr and {Schwardt}, Ludwig and {Seifert-Eckert}, Michael and {Shih}, Albert Y. and {Jain}, Anany Shrey and {Shukla}, Gyanendra and {Sick}, Jonathan and {Simpson}, Chris and {Singanamalla}, Sudheesh and {Singer}, Leo P. and {Singhal}, Jaladh and {Sinha}, Manodeep and {Sip{\H{o}}cz}, Brigitta M. and {Spitler}, Lee R. and {Stansby}, David and {Streicher}, Ole and {{\v{S}}umak}, Jani and {Swinbank}, John D. and {Taranu}, Dan S. and {Tewary}, Nikita and {Tremblay}, Grant R. and {de Val-Borro}, Miguel and {Van Kooten}, Samuel J. and {Vasovi{\'c}}, Zlatan and {Verma}, Shresth and {de Miranda Cardoso}, Jos{\'e} Vin{\'\i}cius and {Williams}, Peter K.~G. and {Wilson}, Tom J. and {Winkel}, Benjamin and {Wood-Vasey}, W.~M. and {Xue}, Rui and {Yoachim}, Peter and {Zhang}, Chen and {Zonca}, Andrea and {Astropy Project Contributors}},
        title = "{The Astropy Project: Sustaining and Growing a Community-oriented Open-source Project and the Latest Major Release (v5.0) of the Core Package}",
      journal = {\apj},
         year = 2022,
        month = aug,
       volume = {935},
       number = {2},
          eid = {167},
        pages = {167},
          doi = {10.3847/1538-4357/ac7c74},
archivePrefix = {arXiv},
       eprint = {2206.14220},
 primaryClass = {astro-ph.IM},
       adsurl = {https://ui.adsabs.harvard.edu/abs/2022ApJ...935..167A}
}

@ARTICLE{2018AJ....156..123A,
       author = {{Astropy Collaboration} and {Price-Whelan}, A.~M. and {Sip{\H{o}}cz}, B.~M. and {G{\"u}nther}, H.~M. and {Lim}, P.~L. and {Crawford}, S.~M. and {Conseil}, S. and {Shupe}, D.~L. and {Craig}, M.~W. and {Dencheva}, N. and {Ginsburg}, A. and {VanderPlas}, J.~T. and {Bradley}, L.~D. and {P{\'e}rez-Su{\'a}rez}, D. and {de Val-Borro}, M. and {Aldcroft}, T.~L. and {Cruz}, K.~L. and {Robitaille}, T.~P. and {Tollerud}, E.~J. and {Ardelean}, C. and {Babej}, T. and {Bach}, Y.~P. and {Bachetti}, M. and {Bakanov}, A.~V. and {Bamford}, S.~P. and {Barentsen}, G. and {Barmby}, P. and {Baumbach}, A. and {Berry}, K.~L. and {Biscani}, F. and {Boquien}, M. and {Bostroem}, K.~A. and {Bouma}, L.~G. and {Brammer}, G.~B. and {Bray}, E.~M. and {Breytenbach}, H. and {Buddelmeijer}, H. and {Burke}, D.~J. and {Calderone}, G. and {Cano Rodr{\'\i}guez}, J.~L. and {Cara}, M. and {Cardoso}, J.~V.~M. and {Cheedella}, S. and {Copin}, Y. and {Corrales}, L. and {Crichton}, D. and {D'Avella}, D. and {Deil}, C. and {Depagne}, {\'E}. and {Dietrich}, J.~P. and {Donath}, A. and {Droettboom}, M. and {Earl}, N. and {Erben}, T. and {Fabbro}, S. and {Ferreira}, L.~A. and {Finethy}, T. and {Fox}, R.~T. and {Garrison}, L.~H. and {Gibbons}, S.~L.~J. and {Goldstein}, D.~A. and {Gommers}, R. and {Greco}, J.~P. and {Greenfield}, P. and {Groener}, A.~M. and {Grollier}, F. and {Hagen}, A. and {Hirst}, P. and {Homeier}, D. and {Horton}, A.~J. and {Hosseinzadeh}, G. and {Hu}, L. and {Hunkeler}, J.~S. and {Ivezi{\'c}}, {\v{Z}}. and {Jain}, A. and {Jenness}, T. and {Kanarek}, G. and {Kendrew}, S. and {Kern}, N.~S. and {Kerzendorf}, W.~E. and {Khvalko}, A. and {King}, J. and {Kirkby}, D. and {Kulkarni}, A.~M. and {Kumar}, A. and {Lee}, A. and {Lenz}, D. and {Littlefair}, S.~P. and {Ma}, Z. and {Macleod}, D.~M. and {Mastropietro}, M. and {McCully}, C. and {Montagnac}, S. and {Morris}, B.~M. and {Mueller}, M. and {Mumford}, S.~J. and {Muna}, D. and {Murphy}, N.~A. and {Nelson}, S. and {Nguyen}, G.~H. and {Ninan}, J.~P. and {N{\"o}the}, M. and {Ogaz}, S. and {Oh}, S. and {Parejko}, J.~K. and {Parley}, N. and {Pascual}, S. and {Patil}, R. and {Patil}, A.~A. and {Plunkett}, A.~L. and {Prochaska}, J.~X. and {Rastogi}, T. and {Reddy Janga}, V. and {Sabater}, J. and {Sakurikar}, P. and {Seifert}, M. and {Sherbert}, L.~E. and {Sherwood-Taylor}, H. and {Shih}, A.~Y. and {Sick}, J. and {Silbiger}, M.~T. and {Singanamalla}, S. and {Singer}, L.~P. and {Sladen}, P.~H. and {Sooley}, K.~A. and {Sornarajah}, S. and {Streicher}, O. and {Teuben}, P. and {Thomas}, S.~W. and {Tremblay}, G.~R. and {Turner}, J.~E.~H. and {Terr{\'o}n}, V. and {van Kerkwijk}, M.~H. and {de la Vega}, A. and {Watkins}, L.~L. and {Weaver}, B.~A. and {Whitmore}, J.~B. and {Woillez}, J. and {Zabalza}, V. and {Astropy Contributors}},
        title = "{The Astropy Project: Building an Open-science Project and Status of the v2.0 Core Package}",
      journal = {\aj},
         year = 2018,
        month = sep,
       volume = {156},
       number = {3},
          eid = {123},
        pages = {123},
          doi = {10.3847/1538-3881/aabc4f},
archivePrefix = {arXiv},
       eprint = {1801.02634},
 primaryClass = {astro-ph.IM},
       adsurl = {https://ui.adsabs.harvard.edu/abs/2018AJ....156..123A}
}

@ARTICLE{2013A&A...558A..33A,
       author = {{Astropy Collaboration} and {Robitaille}, Thomas P. and
         {Tollerud}, Erik J. and {Greenfield}, Perry and {Droettboom}, Michael and
         {Bray}, Erik and {Aldcroft}, Tom and {Davis}, Matt and
         {Ginsburg}, Adam and {Price-Whelan}, Adrian M. and
         {Kerzendorf}, Wolfgang E. and {Conley}, Alexander and {Crighton}, Neil and
         {Barbary}, Kyle and {Muna}, Demitri and {Ferguson}, Henry and
         {Grollier}, Fr{\'e}d{\'e}ric and {Parikh}, Madhura M. and
         {Nair}, Prasanth H. and {Unther}, Hans M. and {Deil}, Christoph and
         {Woillez}, Julien and {Conseil}, Simon and {Kramer}, Roban and
         {Turner}, James E.~H. and {Singer}, Leo and {Fox}, Ryan and
         {Weaver}, Benjamin A. and {Zabalza}, Victor and {Edwards}, Zachary I. and
         {Azalee Bostroem}, K. and {Burke}, D.~J. and {Casey}, Andrew R. and
         {Crawford}, Steven M. and {Dencheva}, Nadia and {Ely}, Justin and
         {Jenness}, Tim and {Labrie}, Kathleen and {Lim}, Pey Lian and
         {Pierfederici}, Francesco and {Pontzen}, Andrew and {Ptak}, Andy and
         {Refsdal}, Brian and {Servillat}, Mathieu and {Streicher}, Ole},
        title = "{Astropy: A community Python package for astronomy}",
      journal = {\aap},
         year = "2013",
        month = "Oct",
       volume = {558},
          eid = {A33},
        pages = {A33},
          doi = {10.1051/0004-6361/201322068},
archivePrefix = {arXiv},
       eprint = {1307.6212},
 primaryClass = {astro-ph.IM},
       adsurl = {https://ui.adsabs.harvard.edu/abs/2013A&A...558A..33A}
}

@article{Simon_2019,
   author = "Simon, Joshua D.",
   title = "The Faintest Dwarf Galaxies", 
   journal= {\araa},
   year = "2019",
   volume = "57",
   number = "Volume 57, 2019",
   pages = "375-415",
   doi = "https://doi.org/10.1146/annurev-astro-091918-104453",
   url = "https://www.annualreviews.org/content/journals/10.1146/annurev-astro-091918-104453",
   publisher = "Annual Reviews",
   issn = "1545-4282",
   type = "Journal Article",
  }

@article{Brown_2014,
doi = {10.1088/0004-637X/796/2/91},
url = {https://dx.doi.org/10.1088/0004-637X/796/2/91},
year = {2014},
month = {nov},
publisher = {The American Astronomical Society},
volume = {796},
number = {2},
pages = {91},
author = {Brown, Thomas M. and Tumlinson, Jason and Geha, Marla and Simon, Joshua D. and Vargas, Luis C. and VandenBerg, Don A. and Kirby, Evan N. and Kalirai, Jason S. and Avila, Roberto J. and Gennaro, Mario and Ferguson, Henry C. and Muñoz, Ricardo R. and Guhathakurta, Puragra and Renzini, Alvio},
title = {THE QUENCHING OF THE ULTRA-FAINT DWARF GALAXIES IN THE REIONIZATION ERA*},
journal = {\apj},
}

@article{Sacchi_2021,
doi = {10.3847/2041-8213/ac2aa3},
url = {https://dx.doi.org/10.3847/2041-8213/ac2aa3},
year = {2021},
month = {oct},
publisher = {The American Astronomical Society},
volume = {920},
number = {1},
pages = {L19},
author = {Sacchi, Elena and Richstein, Hannah and Kallivayalil, Nitya and van der Marel, Roeland and Libralato, Mattia and Zivick, Paul and Besla, Gurtina and Brown, Thomas M. and Choi, Yumi and Deason, Alis and Fritz, Tobias and Geha, Marla and Guhathakurta, Puragra and Jeon, Myoungwon and Kirby, Evan and Majewski, Steven R. and Patel, Ekta and Simon, Joshua D. and Tony Sohn, Sangmo and Tollerud, Erik and Wetzel, Andrew},
title = {Star Formation Histories of Ultra-faint Dwarf Galaxies: Environmental Differences between Magellanic and Non-Magellanic Satellites?*},
journal = {\apjl},
}

@article{Bovill_2009,
doi = {10.1088/0004-637X/693/2/1859},
url = {https://dx.doi.org/10.1088/0004-637X/693/2/1859},
year = {2009},
month = {mar},
publisher = {The American Astronomical Society},
volume = {693},
number = {2},
pages = {1859},
author = {Bovill, Mia S. and Ricotti, Massimo},
title = {PRE-REIONIZATION FOSSILS, ULTRA-FAINT DWARFS, AND THE MISSING GALACTIC SATELLITE PROBLEM},
journal = {\apj},
}

@article{Willman_2012,
doi = {10.1088/0004-6256/144/3/76},
url = {https://dx.doi.org/10.1088/0004-6256/144/3/76},
year = {2012},
month = {aug},
publisher = {The American Astronomical Society},
volume = {144},
number = {3},
pages = {76},
author = {Willman, B. and Strader, J.},
title = {“GALAXY,” DEFINED},
journal = {\apj},
}

@article{Frebel_2012,
doi = {10.1088/0004-637X/759/2/115},
url = {https://dx.doi.org/10.1088/0004-637X/759/2/115},
year = {2012},
month = {oct},
publisher = {The American Astronomical Society},
volume = {759},
number = {2},
pages = {115},
author = {Frebel, Anna and Bromm, Volker},
title = {CHEMICAL SIGNATURES OF THE FIRST GALAXIES: CRITERIA FOR ONE-SHOT ENRICHMENT},
journal = {\apj},
}

@article{York_2000,
doi = {10.1086/301513},
url = {https://dx.doi.org/10.1086/301513},
year = {2000},
month = {sep},
publisher = {},
volume = {120},
number = {3},
pages = {1579},
author = {York, Donald G. and Adelman, J. and Anderson, Jr., John E. and Anderson, Scott F. and Annis, James and Bahcall, Neta A. and Bakken, J. A. and Barkhouser, Robert and Bastian, Steven and Berman, Eileen and Boroski, William N. and Bracker, Steve and Briegel, Charlie and Briggs, John W. and Brinkmann, J. and Brunner, Robert and Burles, Scott and Carey, Larry and Carr, Michael A. and Castander, Francisco J. and Chen, Bing and Colestock, Patrick L. and Connolly, A. J. and Crocker, J. H. and Csabai, István and Czarapata, Paul C. and Davis, John Eric and Doi, Mamoru and Dombeck, Tom and Eisenstein, Daniel and Ellman, Nancy and Elms, Brian R. and Evans, Michael L. and Fan, Xiaohui and Federwitz, Glenn R. and Fiscelli, Larry and Friedman, Scott and Frieman, Joshua A. and Fukugita, Masataka and Gillespie, Bruce and Gunn, James E. and Gurbani, Vijay K. and de Haas, Ernst and Haldeman, Merle and Harris, Frederick H. and Hayes, J. and Heckman, Timothy M. and Hennessy, G. S. and Hindsley, Robert B. and Holm, Scott and Holmgren, Donald J. and Huang, Chi-hao and Hull, Charles and Husby, Don and Ichikawa, Shin-Ichi and Ichikawa, Takashi and Ivezić, Željko and Kent, Stephen and Kim, Rita S. J. and Kinney, E. and Klaene, Mark and Kleinman, A. N. and Kleinman, S. and Knapp, G. R. and Korienek, John and Kron, Richard G. and Kunszt, Peter Z. and Lamb, D. Q. and Lee, B. and Leger, R. French and Limmongkol, Siriluk and Lindenmeyer, Carl and Long, Daniel C. and Loomis, Craig and Loveday, Jon and Lucinio, Rich and Lupton, Robert H. and MacKinnon, Bryan and Mannery, Edward J. and Mantsch, P. M. and Margon, Bruce and McGehee, Peregrine and McKay, Timothy A. and Meiksin, Avery and Merelli, Aronne and Monet, David G. and Munn, Jeffrey A. and Narayanan, Vijay K. and Nash, Thomas and Neilsen, Eric and Neswold, Rich and Newberg, Heidi Jo and Nichol, R. C. and Nicinski, Tom and Nonino, Mario and Okada, Norio and Okamura, Sadanori and Ostriker, Jeremiah P. and Owen, Russell and Pauls, A. George and Peoples, John and Peterson, R. L. and Petravick, Donald and Pier, Jeffrey R. and Pope, Adrian and Pordes, Ruth and Prosapio, Angela and Rechenmacher, Ron and Quinn, Thomas R. and Richards, Gordon T. and Richmond, Michael W. and Rivetta, Claudio H. and Rockosi, Constance M. and Ruthmansdorfer, Kurt and Sandford, Dale and Schlegel, David J. and Schneider, Donald P. and Sekiguchi, Maki and Sergey, Gary and Shimasaku, Kazuhiro and Siegmund, Walter A. and Smee, Stephen and Smith, J. Allyn and Snedden, S. and Stone, R. and Stoughton, Chris and Strauss, Michael A. and Stubbs, Christopher and SubbaRao, Mark and Szalay, Alexander S. and Szapudi, Istvan and Szokoly, Gyula P. and Thakar, Anirudda R. and Tremonti, Christy and Tucker, Douglas L. and Uomoto, Alan and Vanden Berk, Dan and Vogeley, Michael S. and Waddell, Patrick and Wang, Shu-i and Watanabe, Masaru and Weinberg, David H. and Yanny, Brian and Yasuda, Naoki},
title = {The Sloan Digital Sky Survey: Technical Summary},
journal = {\apj},
}

@ARTICLE{Chambers2016,
   author = {{Chambers}, K.~C. and {Magnier}, E.~A. and {Metcalfe}, N. and {et al.}},
    title = "{The Pan-STARRS1 Surveys}",
  journal = {arXiv e-prints},
   archivePrefix = "arXiv",
 primaryClass = "astro-ph.IM",
     year = {2016},
       url = {https://arxiv.org/abs/1612.05560}
}

@article{Shanks_2015,
    author = {Shanks, T. and Metcalfe, N. and Chehade, B. and Findlay, J. R. and Irwin, M. J. and Gonzalez-Solares, E. and Lewis, J. R. and Yoldas, A. Kupcu and Mann, R. G. and Read, M. A. and Sutorius, E. T. W. and Voutsinas, S.},
    title = {The VLT Survey Telescope ATLAS},
    journal = {\mnras},
    volume = {451},
    number = {4},
    pages = {4238-4252},
    year = {2015},
    month = {06},
    issn = {0035-8711},
    doi = {10.1093/mnras/stv1130},
    url = {https://doi.org/10.1093/mnras/stv1130},
    eprint = {https://academic.oup.com/mnras/article-pdf/451/4/4238/3853985/stv1130.pdf},
}

@misc{collaboration2005dark,
    title={The Dark Energy Survey},
    author={{DES Collaboration}},
    year={2005},
    eprint={astro-ph/0510346},
    archivePrefix={arXiv},
    primaryClass={astro-ph},
}

@article{Aihara_2018,
    author = {Aihara, Hiroaki and Arimoto, Nobuo and Armstrong, Robert and Arnouts, Stéphane and Bahcall, Neta A and Bickerton, Steven and Bosch, James and Bundy, Kevin and Capak, Peter L and Chan, James H H and Chiba, Masashi and Coupon, Jean and Egami, Eiichi and Enoki, Motohiro and Finet, Francois and Fujimori, Hiroki and Fujimoto, Seiji and Furusawa, Hisanori and Furusawa, Junko and Goto, Tomotsugu and Goulding, Andy and Greco, Johnny P and Greene, Jenny E and Gunn, James E and Hamana, Takashi and Harikane, Yuichi and Hashimoto, Yasuhiro and Hattori, Takashi and Hayashi, Masao and Hayashi, Yusuke and Hełminiak, Krzysztof G and Higuchi, Ryo and Hikage, Chiaki and Ho, Paul T P and Hsieh, Bau-Ching and Huang, Kuiyun and Huang, Song and Ikeda, Hiroyuki and Imanishi, Masatoshi and Inoue, Akio K and Iwasawa, Kazushi and Iwata, Ikuru and Jaelani, Anton T and Jian, Hung-Yu and Kamata, Yukiko and Karoji, Hiroshi and Kashikawa, Nobunari and Katayama, Nobuhiko and Kawanomoto, Satoshi and Kayo, Issha and Koda, Jin and Koike, Michitaro and Kojima, Takashi and Komiyama, Yutaka and Konno, Akira and Koshida, Shintaro and Koyama, Yusei and Kusakabe, Haruka and Leauthaud, Alexie and Lee, Chien-Hsiu and Lin, Lihwai and Lin, Yen-Ting and Lupton, Robert H and Mandelbaum, Rachel and Matsuoka, Yoshiki and Medezinski, Elinor and Mineo, Sogo and Miyama, Shoken and Miyatake, Hironao and Miyazaki, Satoshi and Momose, Rieko and More, Anupreeta and More, Surhud and Moritani, Yuki and Moriya, Takashi J and Morokuma, Tomoki and Mukae, Shiro and Murata, Ryoma and Murayama, Hitoshi and Nagao, Tohru and Nakata, Fumiaki and Niida, Mana and Niikura, Hiroko and Nishizawa, Atsushi J and Obuchi, Yoshiyuki and Oguri, Masamune and Oishi, Yukie and Okabe, Nobuhiro and Okamoto, Sakurako and Okura, Yuki and Ono, Yoshiaki and Onodera, Masato and Onoue, Masafusa and Osato, Ken and Ouchi, Masami and Price, Paul A and Pyo, Tae-Soo and Sako, Masao and Sawicki, Marcin and Shibuya, Takatoshi and Shimasaku, Kazuhiro and Shimono, Atsushi and Shirasaki, Masato and Silverman, John D and Simet, Melanie and Speagle, Joshua and Spergel, David N and Strauss, Michael A and Sugahara, Yuma and Sugiyama, Naoshi and Suto, Yasushi and Suyu, Sherry H and Suzuki, Nao and Tait, Philip J and Takada, Masahiro and Takata, Tadafumi and Tamura, Naoyuki and Tanaka, Manobu M and Tanaka, Masaomi and Tanaka, Masayuki and Tanaka, Yoko and Terai, Tsuyoshi and Terashima, Yuichi and Toba, Yoshiki and Tominaga, Nozomu and Toshikawa, Jun and Turner, Edwin L and Uchida, Tomohisa and Uchiyama, Hisakazu and Umetsu, Keiichi and Uraguchi, Fumihiro and Urata, Yuji and Usuda, Tomonori and Utsumi, Yousuke and Wang, Shiang-Yu and Wang, Wei-Hao and Wong, Kenneth C and Yabe, Kiyoto and Yamada, Yoshihiko and Yamanoi, Hitomi and Yasuda, Naoki and Yeh, Sherry and Yonehara, Atsunori and Yuma, Suraphong},
    title = {The Hyper Suprime-Cam SSP Survey: Overview and survey design},
    journal = {\pasj},
    volume = {70},
    number = {SP1},
    pages = {S4},
    year = {2017},
    month = {09},
    issn = {0004-6264},
    doi = {10.1093/pasj/psx066},
    url = {https://doi.org/10.1093/pasj/psx066},
    eprint = {https://academic.oup.com/pasj/article-pdf/70/SP1/S4/54675128/pasj_70_sp1_s4.pdf},
}

@article{Drlica-Wagner_2021,
doi = {10.3847/1538-4365/ac079d},
url = {https://dx.doi.org/10.3847/1538-4365/ac079d},
year = {2021},
month = {aug},
publisher = {The American Astronomical Society},
volume = {256},
number = {1},
pages = {2},
author = {Drlica-Wagner, A. and Carlin, J. L. and Nidever, D. L. and Ferguson, P. S. and Kuropatkin, N. and Adamów, M. and {Cerny}, W. and Choi, Y. and Esteves, J. H. and Martínez-Vázquez, C. E. and Mau, S. and Miller, A. E. and Mutlu-Pakdil, B. and Neilsen, E. H. and Olsen, K. A. G. and Pace, A. B. and Riley, A. H. and Sakowska, J. D. and Sand, D. J. and Santana-Silva, L. and Tollerud, E. J. and Tucker, D. L. and Vivas, A. K. and Zaborowski, E. and Zenteno, A. and Abbott, T. M. C. and Allam, S. and Bechtol, K. and Bell, C. P. M. and Bell, E. F. and Bilaji, P. and Bom, C. R. and Carballo-Bello, J. A. and Crnojević, D. and Cioni, M.-R. L. and Diaz-Ocampo, A. and de Boer, T. J. L. and Erkal, D. and Gruendl, R. A. and Hernandez-Lang, D. and Hughes, A. K. and James, D. J. and Johnson, L. C. and Li, T. S. and Mao, Y.-Y. and Martínez-Delgado, D. and Massana, P. and McNanna, M. and Morgan, R. and Nadler, E. O. and Noël, N. E. D. and Palmese, A. and Peter, A. H. G. and Rykoff, E. S. and Sánchez, J. and Shipp, N. and Simon, J. D. and Smercina, A. and Soares-Santos, M. and Stringfellow, G. S. and Tavangar, K. and van der Marel, R. P. and Walker, A. R. and Wechsler, R. H. and Wu, J. F. and Yanny, B. and (DELVE Collaboration) and Fitzpatrick, M. and Huang, L. and Jacques, A. and Nikutta, R. and Scott, A. and (Astro Data Lab)},
title = {The DECam Local Volume Exploration Survey: Overview and First Data Release},
journal = {\apjs},
}

@article{Homma_2019,
    author = {Homma, Daisuke and Chiba, Masashi and Komiyama, Yutaka and Tanaka, Masayuki and Okamoto, Sakurako and Tanaka, Mikito and Ishigaki, Miho N and Hayashi, Kohei and Arimoto, Nobuo and Carlsten, Scott G and Lupton, Robert H and Strauss, Michael A and Miyazaki, Satoshi and Torrealba, Gabriel and Wang, Shiang-Yu and Murayama, Hitoshi},
    title = {Boötes. IV. A new Milky Way satellite discovered in the Subaru Hyper Suprime-Cam Survey and implications for the missing satellite problem},
    journal = {\pasj},
    volume = {71},
    number = {5},
    pages = {94},
    year = {2019},
    month = {07},
    issn = {0004-6264},
    doi = {10.1093/pasj/psz076},
    url = {https://doi.org/10.1093/pasj/psz076},
    eprint = {https://academic.oup.com/pasj/article-pdf/71/5/94/54667478/pasj_71_5_94.pdf},
}

@article{Homma_2024,
    author = {Homma, Daisuke and Chiba, Masashi and Komiyama, Yutaka and Tanaka, Masayuki and Okamoto, Sakurako and Tanaka, Mikito and Ishigaki, Miho N and Hayashi, Kohei and Arimoto, Nobuo and Lupton, Robert H and Strauss, Michael A and Miyazaki, Satoshi and Wang, Shiang-Yu and Murayama, Hitoshi},
    title = {Final results of the search for new Milky Way satellites in the Hyper Suprime-Cam Subaru Strategic Program survey: Discovery of two more candidates},
    journal = {\pasj},
    volume = {76},
    number = {4},
    pages = {733-752},
    year = {2024},
    month = {08},
    issn = {2053-051X},
    doi = {10.1093/pasj/psae044},
    url = {https://doi.org/10.1093/pasj/psae044},
    eprint = {https://academic.oup.com/pasj/article-pdf/76/4/733/58712521/psae044.pdf},
}

@article{Cerny_2021,
doi = {10.3847/2041-8213/ac2d9a},
url = {https://dx.doi.org/10.3847/2041-8213/ac2d9a},
year = {2021},
month = {oct},
publisher = {The American Astronomical Society},
volume = {920},
number = {2},
pages = {L44},
author = {{Cerny}, W. and Pace, A. B. and Drlica-Wagner, A. and Koposov, S. E. and Vivas, A. K. and Mau, S. and Riley, A. H. and Bom, C. R. and Carlin, J. L. and Choi, Y. and Erkal, D. and Ferguson, P. S. and James, D. J. and Li, T. S. and Martínez-Delgado, D. and Martínez-Vázquez, C. E. and Munoz, R. R. and Mutlu-Pakdil, B. and Olsen, K. A. G. and Pieres, A. and Sakowska, J. D. and Sand, D. J. and Simon, J. D. and Smercina, A. and Stringfellow, G. S. and Tollerud, E. J. and Adamów, M. and Hernandez-Lang, D. and Kuropatkin, N. and Santana-Silva, L. and Tucker, D. L. and Zenteno, A. and DELVE Collaboration},
title = {Eridanus IV: an Ultra-faint Dwarf Galaxy Candidate Discovered in the DECam Local Volume Exploration Survey},
journal = {\apjl}
}

@article{Cerny_2023,
doi = {10.3847/1538-4357/aca1c3},
url = {https://doi.org/10.3847/1538-4357/aca1c3},
year = {2023},
month = {jan},
publisher = {The American Astronomical Society},
volume = {942},
number = {2},
pages = {111},
author = {{Cerny}, W. and Simon, J. D. and Li, T. S. and Drlica-Wagner, A. and Pace, A. B. and Martínez-Vázquez, C. E. and Riley, A. H. and Mutlu-Pakdil, B. and Mau, S. and Ferguson, P. S. and Erkal, D. and Munoz, R. R. and Bom, C. R. and Carlin, J. L. and Carollo, D. and Choi, Y. and Ji, A. P. and Manwadkar, V. and Martínez-Delgado, D. and Miller, A. E. and Noël, N. E. D. and Sakowska, J. D. and Sand, D. J. and Stringfellow, G. S. and Tollerud, E. J. and Vivas, A. K. and Carballo-Bello, J. A. and Hernandez-Lang, D. and James, D. J. and Nidever, D. L. and Castellon, J. L. Nilo and Olsen, K. A. G. and Zenteno, A. and (DELVE Collaboration)},
title = {Pegasus IV: Discovery and Spectroscopic Confirmation of an Ultra-faint Dwarf Galaxy in the Constellation Pegasus},
journal = {\apj},
}

@article{Smith_2023,
doi = {10.3847/1538-3881/acdd77},
url = {https://doi.org/10.3847/1538-3881/acdd77},
year = {2023},
month = {jul},
publisher = {The American Astronomical Society},
volume = {166},
number = {2},
pages = {76},
author = {Smith, Simon E. T. and Jensen, Jaclyn and Roediger, Joel and Sestito, Federico and Hayes, Christian R. and McConnachie, Alan W. and Cuillandre, Jean-Charles and Gwyn, Stephen and Magnier, Eugene and Chambers, Ken and Hammer, Francois and Hudson, Mike J. and Martin, Nicolas and Navarro, Julio and Scott, Douglas},
title = {Discovery of a New Local Group Dwarf Galaxy Candidate in UNIONS: Boötes V},
journal = {\aj}
}

@article{Gatto_2024,
	author = {Gatto, Massimiliano and Bellazzini, Michele and Tortora, Crescenzo and Ripepi, Vincenzo and Dall’Ora, Massimo and Cignoni, Michele and Kuijken, Konrad and Hildebrandt, Hendrik and Zhang, Shiyang and de Jong, Jelte and Napolitano, Nicola R. and Smith, Simon E. T.},
	title = {New KiDS in town - Sextans II: A new stellar system on the outskirts of the Milky Way},
	DOI= "10.1051/0004-6361/202348554",
	url= "https://doi.org/10.1051/0004-6361/202348554",
	journal = {\aap},
	year = 2024,
	volume = 681,
	pages = "L13",
}

@article{Tan_2026,
doi = {10.3847/1538-4357/ae43e2},
url = {https://doi.org/10.3847/1538-4357/ae43e2},
year = {2026},
month = {mar},
publisher = {The American Astronomical Society},
volume = {1000},
number = {1},
pages = {46},
author = {Tan, C. Y. and {Cerny}, W. and Pace, A. B. and Sharp, J. A. and Overdeck, K. and Drlica-Wagner, A. and Simon, J. D. and Mutlu-Pakdil, B. and Sand, D. J. and Senkevich, A. M. and Erkal, D. and Ferguson, P. S. and Sobreira, F. and Atzberger, K. R. and Carlin, J. L. and Chiti, A. and Crnojević, D. and Ji, A. P. and Johnson, L. C. and Li, T. S. and Limberg, G. and Martínez-Vázquez, C. E. and Medina, G. E. and Placco, V. M. and Riley, A. H. and Tollerud, E. J. and Vivas, A. K. and Abbott, T. M. C. and Aguena, M. and Alves, O. and Bacon, D. and Bocquet, S. and Brooks, D. and Burke, D. L. and Camilleri, R. and Carballo-Bello, J. A. and Carnero Rosell, A. and Carretero, J. and Cheng, T.-Y. and Choi, Y. and da Costa, L. N. and da Silva Pereira, M. E. and Davis, T. M. and De Vicente, J. and Desai, S. and Doel, P. and Everett, S. and Flaugher, B. and Frieman, J. and García-Bellido, J. and Gruen, D. and Gutierrez, G. and Hinton, S. R. and Hollowood, D. L. and James, D. J. and Kuehn, K. and Lee, S. and Marshall, J. L. and Mena-Fernández, J. and Menanteau, F. and Miquel, R. and Myles, J. and Navabi, M. and Nidever, D. L. and Noël, N. E. D. and Ogando, R. L. C. and Plazas Malagón, A. A. and Porredon, A. and Samuroff, S. and Sanchez, E. and Sanchez Cid, D. and Sevilla-Noarbe, I. and Smith, M. and Stringfellow, G. S. and Suchyta, E. and Swanson, M. E. C. and Vikram, V. and Walker, A. R. and Zenteno, A. and (DELVE and DES Collaborations)},
title = {Ultra-faint Milky Way Satellites Discovered in Carina, Phoenix, and Telescopium with DELVE Data Release 3},
journal = {\apj}
}

@article{Fadely_2011,
doi = {10.1088/0004-6256/142/3/88},
url = {https://dx.doi.org/10.1088/0004-6256/142/3/88},
year = {2011},
month = {aug},
publisher = {The American Astronomical Society},
volume = {142},
number = {3},
pages = {88},
author = {Fadely, Ross and Willman, Beth and Geha, Marla and Walsh, Shane and Muñoz, Ricardo R. and Jerjen, Helmut and Vargas, Luis C. and Da Costa, Gary S.},
title = {SEGUE 3: AN OLD, EXTREMELY LOW LUMINOSITY STAR CLUSTER IN THE MILKY WAY's HALO},
journal = {\aj}
}

@article{Munoz_2012,
doi = {10.1088/2041-8205/753/1/L15},
url = {https://dx.doi.org/10.1088/2041-8205/753/1/L15},
year = {2012},
month = {jun},
publisher = {The American Astronomical Society},
volume = {753},
number = {1},
pages = {L15},
author = {Muñoz, R. R. and Geha, M. and Côté, P. and Vargas, L. C. and Santana, F. A. and Stetson, P. and Simon, J. D. and Djorgovski, S. G.},
title = {THE DISCOVERY OF AN ULTRA-FAINT STAR CLUSTER IN THE CONSTELLATION OF URSA MINOR*},
journal = {\apjl}
}

@article{Balbinot_2013,
doi = {10.1088/0004-637X/767/2/101},
url = {https://dx.doi.org/10.1088/0004-637X/767/2/101},
year = {2013},
month = {apr},
publisher = {The American Astronomical Society},
volume = {767},
number = {2},
pages = {101},
author = {Balbinot, E. and Santiago, B. X. and da Costa, L. and Maia, M. A. G. and Majewski, S. R. and Nidever, D. and Rocha-Pinto, H. J. and Thomas, D. and Wechsler, R. H. and Yanny, B.},
title = {A NEW MILKY WAY HALO STAR CLUSTER IN THE SOUTHERN GALACTIC SKY},
journal = {\apj}
}

@article{Koposov_2017,
    author = {Koposov, Sergey E. and Belokurov, V. and Torrealba, G.},
    title = {Gaia 1 and 2. A pair of new Galactic star clusters},
    journal = {\mnras},
    volume = {470},
    number = {3},
    pages = {2702-2709},
    year = {2017},
    month = {05},
    issn = {0035-8711},
    doi = {10.1093/mnras/stx1182},
    url = {https://doi.org/10.1093/mnras/stx1182},
    eprint = {https://academic.oup.com/mnras/article-pdf/470/3/2702/18314028/stx1182.pdf},
}

@article{Torrealba_2019,
    author = {Torrealba, G and Belokurov, V and Koposov, S E},
    title = {Nine tiny star clusters in Gaia DR1, PS1, and DES},
    journal = {\mnras},
    volume = {484},
    number = {2},
    pages = {2181-2197},
    year = {2019},
    month = {01},
    issn = {0035-8711},
    doi = {10.1093/mnras/stz071},
    url = {https://doi.org/10.1093/mnras/stz071},
    eprint = {https://academic.oup.com/mnras/article-pdf/484/2/2181/27620562/stz071.pdf},
}

@article{Mau_2020, 
doi = {10.3847/1538-4357/ab6c67},
url = {https://dx.doi.org/10.3847/1538-4357/ab6c67},
year = {2020},
month = {feb},
publisher = {The American Astronomical Society},
volume = {890},
number = {2},
pages = {136},
author = {Mau, S. and {Cerny}, W. and Pace, A. B. and Choi, Y. and Drlica-Wagner, A. and Santana-Silva, L. and Riley, A. H. and Erkal, D. and Stringfellow, G. S. and Adamów, M. and Carlin, J. L. and Gruendl, R. A. and Hernandez-Lang, D. and Kuropatkin, N. and Li, T. S. and Martínez-Vázquez, C. E. and Morganson, E. and Mutlu-Pakdil, B. and Neilsen, E. H. and Nidever, D. L. and Olsen, K. A. G. and Sand, D. J. and Tollerud, E. J. and Tucker, D. L. and Yanny, B. and Zenteno, A. and Allam, S. and Barkhouse, W. A. and Bechtol, K. and Bell, E. F. and Balaji, P. and Crnojević, D. and Esteves, J. and Ferguson, P. S. and Gallart, C. and Hughes, A. K. and James, D. J. and Jethwa, P. and Johnson, L. C. and Kuehn, K. and Majewski, S. and Mao, Y.-Y. and Massana, P. and McNanna, M. and Monachesi, A. and Nadler, E. O. and Noël, N. E. D. and Palmese, A. and Paz-Chinchon, F. and Pieres, A. and Sanchez, J. and Shipp, N. and Simon, J. D. and Soares-Santos, M. and Tavangar, K. and van der Marel, R. P. and Vivas, A. K. and Walker, A. R. and Wechsler, R. H. and (DELVE Collaboration)},
title = {Two Ultra-faint Milky Way Stellar Systems Discovered in Early Data from the DECam Local Volume Exploration Survey},
journal = {\apj}
}

@article{Forbes_2010,
    author = {Forbes, Duncan A. and Bridges, Terry},
    title = {Accreted versus in situ Milky Way globular clusters},
    journal = {\mnras},
    volume = {404},
    number = {3},
    pages = {1203-1214},
    year = {2010},
    month = {05},
    issn = {0035-8711},
    doi = {10.1111/j.1365-2966.2010.16373.x},
    url = {https://doi.org/10.1111/j.1365-2966.2010.16373.x},
    eprint = {https://academic.oup.com/mnras/article-pdf/404/3/1203/18692252/mnras0404-1203.pdf},
}

@article{Massari_2019,
	author = {Massari, D. and Koppelman, H. H. and Helmi, A.},
	title = {Origin of the system of globular clusters in the Milky Way},
	DOI= "10.1051/0004-6361/201936135",
	url= "https://doi.org/10.1051/0004-6361/201936135",
	journal = {\aap},
	year = 2019,
	volume = 630,
	pages = "L4",
}

@article{Belokurov_2024,
    author = {Belokurov, Vasily and Kravtsov, Andrey},
    title = {In-situ versus accreted Milky Way globular clusters: a new classification method and implications for cluster formation},
    journal = {\mnras},
    volume = {528},
    number = {2},
    pages = {3198-3216},
    year = {2024},
    month = {02},
    doi = {10.1093/mnras/stad3920},
    url = {https://doi.org/10.1093/mnras/stad3920},
    eprint = {https://academic.oup.com/mnras/article-pdf/528/2/3198/56553514/stad3920.pdf},
}

@article{Viraj_2022,
    author = {Manwadkar, Viraj and Kravtsov, Andrey V},
    title = {Forward-modelling the luminosity, distance, and size distributions of the Milky Way satellites},
    journal = {\mnras},
    volume = {516},
    number = {3},
    pages = {3944-3971},
    year = {2022},
    month = {11},
    issn = {0035-8711},
    doi = {10.1093/mnras/stac2452},
    url = {https://doi.org/10.1093/mnras/stac2452},
    eprint = {https://academic.oup.com/mnras/article-pdf/516/3/3944/45948734/stac2452.pdf},
}

@misc{Ahvazi_2025,
      author={Niusha Ahvazi and Andrew B. Pace and Christopher T. Garling and Xiaowei Ou and Nitya Kallivayalil and Paul Torrey and Andrew Benson and Aklant Bhowmick and Núria Torres-Albà and Alex M. Garcia and Alejandro Saravia and Jonathan Kho and Jack T. Warfield and Kaia R. Atzberger},
      year={2025},
      eprint={2511.15808},
      journal = {arXiv e-prints},
      archivePrefix = "arXiv",
      primaryClass={astro-ph.GA},
      url={https://arxiv.org/abs/2511.15808}, 
}

@article{Simon_2024,
doi = {10.3847/1538-4357/ad85dd},
url = {https://doi.org/10.3847/1538-4357/ad85dd},
year = {2024},
month = {nov},
publisher = {The American Astronomical Society},
volume = {976},
number = {2},
pages = {256},
author = {Simon, Joshua D. and Li, Ting S. and Ji, Alexander P. and Pace, Andrew B. and Hansen, Terese T. and {Cerny}, William and Escala, Ivanna and Koposov, Sergey E. and Drlica-Wagner, Alex and Mau, Sidney and Kirby, Evan N.},
title = {Eridanus III and DELVE 1: Carbon-rich Primordial Star Clusters or the Smallest Dwarf Galaxies?*},
journal = {\apj}
}

@misc{Cerny_2026b,
      author={William Cerny and Ting S. Li and Andrew B. Pace and Joshua D. Simon and Marla Geha and Alexander P. Ji and Alex Drlica-Wagner and Jordan Bruce and Oleg Y. Gnedin and Eric F. Bell and Sidney Mau and Ivanna Escala and Daisy Bissonette and Alessandro Savino and Anirudh Chiti and Evan N. Kirby},
      year={2026},
      journal = {arXiv e-prints},
      eprint={2602.17652},
      archivePrefix="arXiv",
      primaryClass="astro-ph.GA",
      url={https://arxiv.org/abs/2602.17652}, 
}

@article{Cerny_2026a,
doi = {10.3847/2041-8213/ae29b8},
url = {https://doi.org/10.3847/2041-8213/ae29b8},
year = {2026},
month = {feb},
publisher = {The American Astronomical Society},
volume = {999},
number = {1},
pages = {L8},
author = {{Cerny}, William and Bissonette, Daisy and Ji, Alexander P. and Geha, Marla and Chiti, Anirudh and Smith, Simon E.T. and Simon, Joshua D. and Pace, Andrew B. and Kirby, Evan N. and Venn, Kim A. and Li, Ting S. and Luna, Alice M.},
title = {No Observational Evidence for Dark Matter Nor a Large Metallicity Spread in the Extreme Milky Way Satellite Ursa Major III/UNIONS 1},
journal = {\apjl}
}

@article{Ivezic_2019,
doi = {10.3847/1538-4357/ab042c},
url = {https://dx.doi.org/10.3847/1538-4357/ab042c},
year = {2019},
month = {mar},
publisher = {The American Astronomical Society},
volume = {873},
number = {2},
pages = {111},
author = {Ivezi{\'c}, {\v Z}eljko and Kahn, Steven M. and Tyson, J. Anthony and Abel, Bob  and others},
title = {LSST: From Science Drivers to Reference Design and Anticipated Data Products},
journal = {\apj},

}

@inproceedings{Davies_1997,
author = {Roger Llewelyn Davies and Jeremy R. Allington-Smith and P. Bettess and E. Chadwick and Robert Content and George N. Dodsworth and Roger Haynes and David Lee and Ian J. Lewis and John Webster and Eli Ettedgui-Atad and Steven M. Beard and Maureen A. Ellis and Peter R. Hastings and Phil R. Williams and Tim Bond and David Crampton and Timothy J. Davidge and J. Murray Fletcher and Brian Leckie and Christopher L. Morbey and Richard G. Murowinski and Scott C. Roberts and Leslie K. Saddlemyer and Jerry Sebesta and James R. Stilburn and Kei Szeto},
title = {{GMOS: the GEMINI Multiple Object Spectrographs}},
volume = {2871},
booktitle = {Optical Telescopes of Today and Tomorrow},
publisher = {SPIE},
pages = {1099 -- 1106},
year = {1997},
doi = {10.1117/12.268996},
URL = {https://doi.org/10.1117/12.268996}
}

@article{Hook_2004,
doi = {10.1086/383624},
url = {https://doi.org/10.1086/383624},
year = {2004},
month = {apr},
publisher = {The University of Chicago Press},
volume = {116},
number = {819},
pages = {425},
author = {Hook, I. M. and Jørgensen, Inger and Allington‐Smith, J. R. and Davies, R. L. and Metcalfe, N. and Murowinski, R. G. and Crampton, D.},
title = {The Gemini–North Multi‐Object Spectrograph: Performance in Imaging, Long‐Slit, and Multi‐Object Spectroscopic Modes},
journal = {\pasp}
}

@article{Labrie_2023,
doi = {10.3847/2515-5172/ad0044},
url = {https://doi.org/10.3847/2515-5172/ad0044},
year = {2023},
month = {oct},
publisher = {The American Astronomical Society},
volume = {7},
number = {10},
pages = {214},
author = {Labrie, K. and Simpson, C. and Cardenes, R. and Turner, J. and Soraisam, M. and Quint, B. and Oberdorf, O. and Placco, V. M. and Berke, D. and Smirnova, O. and Conseil, S. and Vacca, W. D. and Thomas-Osip, J.},
title = {DRAGONS—A Quick Overview},
journal = {RNAAS}
}

@article{Stetson_1987,
doi = {10.1086/131977},
url = {https://doi.org/10.1086/131977},
year = {1987},
month = {mar},
publisher = {The Astronomical Society of the Pacific},
volume = {99},
number = {613},
pages = {191},
author = {Stetson, Peter B.},
title = {DAOPHOT: A COMPUTER PROGRAM FOR CROWDED-FIELD STELLAR PHOTOMETRY},
journal = {\pasp}
}

@article{Simon_2021,
doi = {10.3847/1538-4357/abd31b},
url = {https://dx.doi.org/10.3847/1538-4357/abd31b},
year = {2021},
month = {feb},
publisher = {The American Astronomical Society},
volume = {908},
number = {1},
pages = {18},
author = {Joshua D. Simon and Thomas M. Brown and Alex Drlica-Wagner and Ting S. Li and Roberto J. Avila and Keith Bechtol and Gisella Clementini and Denija Crnojević and Alessia Garofalo and Marla Geha and David J. Sand and Jay Strader and Beth Willman},
title = {Eridanus II: A Fossil from Reionization with an Off-center Star Cluster},
journal = {\apj}
}

@article{Drlica-Wagner_2020,
doi = {10.3847/1538-4357/ab7eb9},
url = {https://doi.org/10.3847/1538-4357/ab7eb9},
year = {2020},
month = {apr},
publisher = {The American Astronomical Society},
volume = {893},
number = {1},
pages = {47},
author = {Drlica-Wagner, A. and Bechtol, K. and Mau, S. and McNanna, M. and Nadler, E. O. and Pace, A. B. and Li, T. S. and Pieres, A. and Rozo, E. and Simon, J. D. and Walker, A. R. and Wechsler, R. H. and Abbott, T. M. C. and Allam, S. and Annis, J. and Bertin, E. and Brooks, D. and Burke, D. L. and Rosell, A. Carnero and Carrasco Kind, M. and Carretero, J. and Costanzi, M. and da Costa, L. N. and De Vicente, J. and Desai, S. and Diehl, H. T. and Doel, P. and Eifler, T. F. and Everett, S. and Flaugher, B. and Frieman, J. and García-Bellido, J. and Gaztanaga, E. and Gruen, D. and Gruendl, R. A. and Gschwend, J. and Gutierrez, G. and Honscheid, K. and James, D. J. and Krause, E. and Kuehn, K. and Kuropatkin, N. and Lahav, O. and Maia, M. A. G. and Marshall, J. L. and Melchior, P. and Menanteau, F. and Miquel, R. and Palmese, A. and Plazas, A. A. and Sanchez, E. and Scarpine, V. and Schubnell, M. and Serrano, S. and Sevilla-Noarbe, I. and Smith, M. and Suchyta, E. and Tarle, G. and (DES Collaboration)},
title = {Milky Way Satellite Census. I. The Observational Selection Function for Milky Way Satellites in DES Y3 and Pan-STARRS DR1},
journal = {\apj}
}

@article{Drlica-Wagner_2022,
doi = {10.3847/1538-4365/ac78eb},
url = {https://doi.org/10.3847/1538-4365/ac78eb},
year = {2022},
month = {aug},
publisher = {The American Astronomical Society},
volume = {261},
number = {2},
pages = {38},
author = {Drlica-Wagner, A. and Ferguson, P. S. and Adamów, M. and Aguena, M. and Allam, S. and Andrade-Oliveira, F. and Bacon, D. and Bechtol, K. and Bell, E. F. and Bertin, E. and Bilaji, P. and Bocquet, S. and Bom, C. R. and Brooks, D. and Burke, D. L. and Carballo-Bello, J. A. and Carlin, J. L. and Carnero Rosell, A. and Carrasco Kind, M. and Carretero, J. and Castander, F. J. and {Cerny}, W. and Chang, C. and Choi, Y. and Conselice, C. and Costanzi, M. and Crnojević, D. and Costa, L. N. da and Vicente, J. De and Desai, S. and Esteves, J. and Everett, S. and Ferrero, I. and Fitzpatrick, M. and Flaugher, B. and Friedel, D. and Frieman, J. and García-Bellido, J. and Gatti, M. and Gaztanaga, E. and Gerdes, D. W. and Gruen, D. and Gruendl, R. A. and Gschwend, J. and Hartley, W. G. and Hernandez-Lang, D. and Hinton, S. R. and Hollowood, D. L. and Honscheid, K. and Hughes, A. K. and Jacques, A. and James, D. J. and Johnson, M. D. and Kuehn, K. and Kuropatkin, N. and Lahav, O. and Li, T. S. and Lidman, C. and Lin, H. and March, M. and Marshall, J. L. and Martínez-Delgado, D. and Martínez-Vázquez, C. E. and Massana, P. and Mau, S. and McNanna, M. and Melchior, P. and Menanteau, F. and Miller, A. E. and Miquel, R. and Mohr, J. J. and Morgan, R. and Mutlu-Pakdil, B. and Muñoz, R. R. and Neilsen, E. H. and Nidever, D. L. and Nikutta, R. and Nilo Castellon, J. L. and Noël, N. E. D. and Ogando, R. L. C. and Olsen, K. A. G. and Pace, A. B. and Palmese, A. and Paz-Chinchón, F. and Pereira, M. E. S. and Pieres, A. and Plazas Malagón, A. A. and Prat, J. and Riley, A. H. and Rodriguez-Monroy, M. and Romer, A. K. and Roodman, A. and Sako, M. and Sakowska, J. D. and Sanchez, E. and Sánchez, F. J. and Sand, D. J. and Santana-Silva, L. and Santiago, B. and Schubnell, M. and Serrano, S. and Sevilla-Noarbe, I. and Simon, J. D. and Smith, M. and Soares-Santos, M. and Stringfellow, G. S. and Suchyta, E. and Suson, D. J. and Tan, C. Y. and Tarle, G. and Tavangar, K. and Thomas, D. and To, C. and Tollerud, E. J. and Troxel, M. A. and Tucker, D. L. and Varga, T. N. and Vivas, A. K. and Walker, A. R. and Weller, J. and Wilkinson, R. D. and Wu, J. F. and Yanny, B. and Zaborowski, E. and Zenteno, A. and (DELVE Collaboration, DES Collaboration, Astro Data Lab)},
title = {The DECam Local Volume Exploration Survey Data Release 2},
journal = {\apjs}
}

@article{Cerny_2023b,
doi = {10.3847/1538-4357/acdd78},
url = {https://dx.doi.org/10.3847/1538-4357/acdd78},
year = {2023},
month = {jul},
publisher = {The American Astronomical Society},
volume = {953},
number = {1},
pages = {1},
author = {W. Cerny and C. E. Martínez-Vázquez and A. Drlica-Wagner and A. B. Pace and B. Mutlu-Pakdil and T. S. Li and others},
title = {Six More Ultra-faint Milky Way Companions Discovered in the DECam Local Volume Exploration Survey},
journal = {\apj}
}

@ARTICLE{Plummer1911,
       author = {{Plummer}, H.~C.},
        title = "{On the problem of distribution in globular star clusters}",
      journal = {\mnras},
         year = 1911,
        month = mar,
       volume = {71},
        pages = {460-470},
          doi = {10.1093/mnras/71.5.460},
       adsurl = {https://ui.adsabs.harvard.edu/abs/1911MNRAS..71..460P}
}
\bibliographystyle{aasjournalv7}



\end{document}